\documentclass[aps,prl,reprint,superscriptaddress,longbibliography,floatfix]{revtex4-2}
\usepackage[T1]{fontenc}
\usepackage{lmodern}
\usepackage{amsmath,amssymb,amsthm,graphicx,bm,booktabs}
\usepackage[hidelinks]{hyperref}

\newcommand{\ind}{\mathbf{1}}
\newcommand{\papertitle}{Predictable dragon kings amid scale-free avalanches in random directed polymers}

\newcommand{\PP}{\Pr}
\newcommand{\EE}{\mathbb{E}}
\newif\ifRDPshowSMtoc
\newcommand{\RDPStartSMContents}{\RDPshowSMtoctrue}
\theoremstyle{plain}
\newtheorem{theorem}{Theorem}
\newtheorem{proposition}{Proposition}
\newtheorem{lemma}{Lemma}
\newtheorem{corollary}{Corollary}

\begin{document}
\title{\papertitle}

\author{Didier Sornette}
\email[Corresponding author: ]{dsornette@ethz.ch}
\affiliation{Institute of Risk Analysis, Prediction and Management (Risks-X), Academy for Advanced Interdisciplinary Studies, Southern University of Science and Technology, Shenzhen 518055, China}
\author{Davide Zaccagnino}
\email{zaccagnino@sustech.edu.cn}
\affiliation{Institute of Risk Analysis, Prediction and Management (Risks-X), Academy for Advanced Interdisciplinary Studies, Southern University of Science and Technology, Shenzhen 518055, China}
\affiliation{Istituto Nazionale di Geofisica e Vulcanologia, Via di Vigna Murata 605, 00143 Rome, Italy}

\begin{abstract}
Can extreme avalanches be more predictable than the
scale-free events surrounding them?
We study a boundary-driven random directed polymer
in $(1+1)$ dimensions, of length $L$, whose ordinary
avalanche sizes follow $p(S)\propto S^{-7/5}$.
System-scale events of size $S\sim L^{5/3}$,
identified as dragon kings, arise when competing
families of optimal paths exchange dominance.
The polymer's continuum connection to forced inviscid
Burgers dynamics provides a Hamilton--Jacobi relation
that motivates a training-free precursor measuring
the loading of the current optimal path.
This observable forecasts dragon kings out of sample
(AUC $\simeq 0.86$), whereas its predictive skill for
small avalanches approaches chance as $L$ increases.
The contrast demonstrates how a distinct generating
mechanism can make extreme events more predictable
than ordinary scale-free fluctuations.
\end{abstract}

\maketitle

In many driven disordered systems, such as earthquakes, fracture, magnetic and plastic avalanches, financial losses, 
avalanche sizes often span several orders of magnitude and exhibit approximate power law distributions ~\cite{bak1987,fisher1998,sethna2001,sornette2006book,pruessner2012,salje2014,clauset2009}. A common reading of scale invariance is that a large event is a small one that failed to stop, so that its final size cannot be known in advance~\cite{bak1996,geller1997}. 
A mechanism-based alternative proposes that exceptionally large events 
may arise from amplifying processes distinct from those generating ordinary fluctuations 
and therefore may be more predictable~\cite{sornette2002}. Such events, later named dragon kings (DKs)~\cite{sornette2009,sornette2012}, stand apart from the distribution of the bulk, which is often, but not necessarily, a power law~\cite{laherrere1998,pisarenko2012,janczura2012}. Testing this conjecture requires a system with (i) a scale-free background and a DK population of known origin, (ii) an identification of DKs by mechanism rather than by size, and (iii) out-of-sample forecasts compared across event sizes. 
Previous DK prediction studies concerned low-dimensional chaotic oscillators without a scale-free background~\cite{cavalcante2013}, or cascade failures whose eventual size became apparent only after initiation~\cite{lin2018}. An advance forecast test contrasting dragon kings with ordinary avalanches across an extended scale-free system has remained lacking.
Establishing this distinction would show how mechanism-specific precursors can make the most consequential events more predictable than the scale-free fluctuations surrounding them, opening a mechanism-based route to anticipating
the rare catastrophes that disproportionately shape natural,
biological, economic, financial, and social systems.

We test this conjecture in the $(1+1)$-dimensional random
directed polymer (RDP), a paradigmatic minimal model of
glassy optimization in quenched disorder, driven by
simultaneously translating its endpoints~\cite{jogi1998}.
Its connections to spin-glass physics,
Kardar--Parisi--Zhang (KPZ) universality, and Burgers
turbulence~\cite{kpz1986,halpin1995,bec2007}
provide complementary insights: the transverse wandering
law $W\sim L^{2/3}$ sets the scale of the largest
avalanches, $S\sim L^{5/3}$, while the Hamilton--Jacobi
formulation of Burgers dynamics relates exchanges
of competing optimal paths to shocks.
We show that dragon kings (DKs) arise from switches
between system-size families of optimal paths
(consecutive minimizers sharing common bonds).
Their out-of-sample predictability remains high as
$L$ increases, with forecasting skill jumping sharply
at the DK scale, whereas ordinary scale-free avalanches
remain at most weakly predictable.
Crucially, a training-free observable derived from
the Hamilton--Jacobi endpoint-variation relation
captures this distinctive DK predictability, directly
linking successful forecasting to the physical mechanism
generating the largest events.

\textit{Model and avalanche scaling.} Directed lattice paths $y(x)$, $x=0,\ldots,L$, take steps $y(x+1)-y(x)\in\{-1,0,1\}$ in a frozen landscape of independent site energies $\eta(x,y)$ uniform on $[0,1]$. At driving step $t$, both endpoints sit at $y=t$.
Let \(M_L(a,b)\) denote the minimum path energy between endpoints at heights \(a\) and \(b\); the driven polymer has energy 
\begin{equation}
E_t=M_L(t,t)=\min_{y(0)=y(L)=t}\sum_{x=0}^{L}\eta\big(x,y(x)\big),
\label{eq:energy}
\end{equation}
found exactly by transfer matrices~\cite{kardar1987}. Advancing $t$ by $1$ forces a rearrangement, an avalanche, of area
\begin{equation}
S_t=\sum_{x=0}^{L}w_x\left[y_t(x)-y_{t-1}(x)\right],
\label{eq:area}
\end{equation}
with trapezoidal weights $w_0=w_L=1/2$ and $w_x=1$ otherwise, which is non-negative because successive optima cannot cross~\cite{SM}. 

\begin{figure}[t]
\centering\includegraphics[width=\columnwidth]{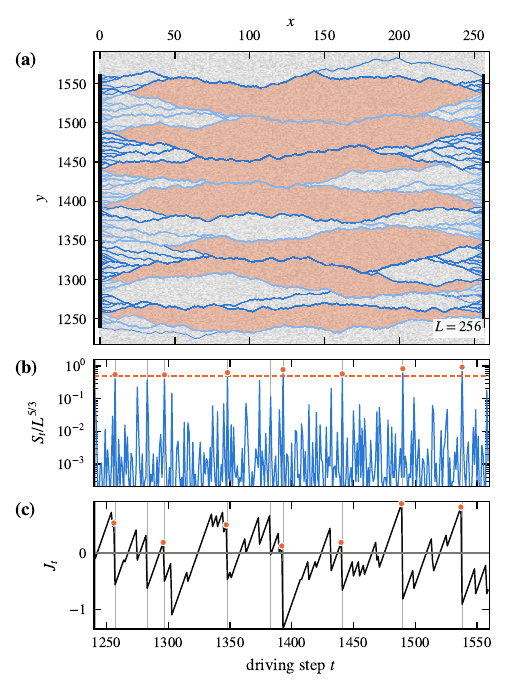}
\caption{Optimal paths, avalanches and loading for $L=256$. (a) Successive optima on the frozen landscape (gray scale: site energy $\eta$, darker is higher), colored alternately by family (dark/light blue); orange areas are the avalanches with $s=S/L^{5/3}\ge1/2$ (StatDKs). 
(b) Avalanche size $S_t/L^{5/3}$; dashed line, StatDK threshold; gray lines, family boundaries. (c) End-slope contrast $J_t(L/8)$ [Eq.~\eqref{eq:tilt}] versus driving step $t$; orange dots mark $J_{t-1}(L/8)$ (\ref{eq:tilt}) immediately before a StatDK.}
\label{fig:model}
\end{figure}

\begin{figure}[t]
\centering\includegraphics[width=0.9\columnwidth]{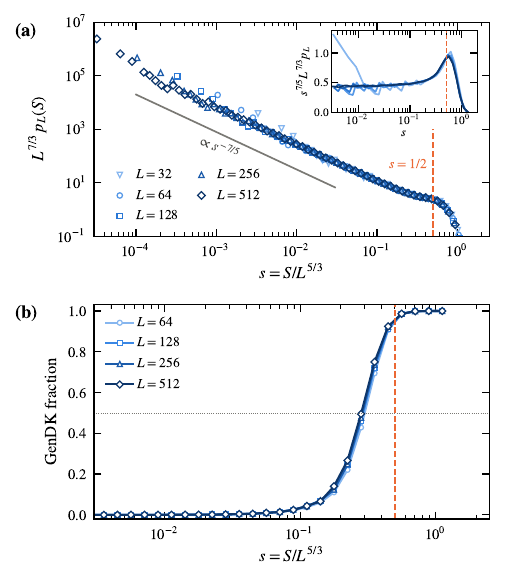}
\caption{(a) Scaling collapse of the avalanche-size density, $L^{7/3}p_L(S)$ versus $s=S/L^{5/3}$, eight landscapes per $L$. Dashed line: StatDK threshold $s=1/2$. Inset: compensated density $s^{7/5}L^{7/3}p_L$, flat for the power law, revealing the DK population. (b) Fraction of avalanches of size $s$ that are GenDKs (family switches).}
\label{fig:dist}
\end{figure}

As the endpoints advance, successive optimal paths
form a nested hierarchy of branching and merging
corridors [Fig.~\ref{fig:model}(a)]~\cite{jogi1998}.
This geometry provides a mathematical foundation for
the power law distribution of avalanches (Fig.~\ref{fig:dist}(a)).
In an exactly solvable exponential last-passage model
with the same boundary-driving protocol, finite-geodesic
coalescence and multiplicity estimates
~\cite{zhang2020,balazs2026} yield two-sided cumulative-tail
bounds $\Pr(S_N\geq S)\asymp S^{-2/5}$ over
$S_0\leq S\leq\varepsilon N^{5/3}$
(proof in \cite{SM}).
The essential mechanism is that neighboring geodesics
remain distinct over longitudinal scale $r$ with
probability $\sim r^{-2/3}$, while their rearrangements
sweep areas of order $r^{5/3}$, yielding the cumulative
exponent $2/5$.

For the present three-step polymer, an independent
scaling argument gives the corresponding density
exponent. Summing Eq.~\eqref{eq:area} over driving
steps cancels all intermediate path positions, yielding
the exact long-time mean $\langle S\rangle=L$ for any
disorder realization.
KPZ transverse wandering, $W\sim L^\zeta$ with
$\zeta=2/3$, sets the characteristic cutoff
$S_c\sim L^{1+\zeta}=L^{5/3}$.
Assuming a power law density $p_L(S)\sim 1/S^{1+\mu}$
below this cutoff, the sum rule requires
$\langle S\rangle\sim S_c^{1-\mu}\sim L$, giving
$
\mu=1-\frac{1}{1+\zeta}={2 \over 5},
$
Thus, the rigorous geometric result  \cite{SM} and the independent
scaling argument converge on the cumulative exponent
$\mu=2/5$, which is expected to hold for the present
three-step polymer by universality of $(1+1)$-dimensional
directed-polymer scaling across different lattice
geometries and disorder distributions.

Simulations [eight landscapes per $L=64,\ldots,512$,
$2^{18}$ driving steps each; End Matter (Appendix A)]
reproduce $\langle S\rangle/L=1$ to four digits and
confirm the finite-size scaling
$p_L(S)=L^{-7/3}f(s)$, with $s\equiv S/L^{5/3}$
[Fig.~\ref{fig:dist}(a)].
The prefactor $L^{-7/3}$ follows from the power law
$p_L(S)\propto S^{-7/5}$ evaluated at the characteristic
scale $S\sim L^{5/3}$.
The fitted exponent approaches $7/5$ as $L$ grows
($\tau_{\rm eff}=1.19$, $1.30$, $1.33$ and $1.35$
for $L=64$--$512$), consistent with the finite-size
law $7/5-2.9L^{-2/3}$ of Ref.~\cite{jogi1998}.
The compensated density $s^{7/5}L^{7/3}p_L(S)$,
constant for the power law population, reveals an
excess centered at $s\simeq 1/2$
[inset of Fig.~\ref{fig:dist}(a)].
We call statistical DKs (StatDKs, event $D$)
the avalanches with $s\ge 1/2$.

\textit{Path families and dragon kings.}
Let $\mathcal E_t$ denote the lattice edges of the optimal path
at step $t$. We group consecutive optimal paths into a
\emph{family} as long as at least one lattice edge is shared
by every path in the group. The shared-edge set evolves as
$B_t=B_{t-1}\cap\mathcal E_t$; when it becomes empty, the
family ends and a new one begins with $B_t=\mathcal E_t$.
These families form the system-size corridors of
Fig.~\ref{fig:model}(a) and are renewed at rate
$ 1.24 (\pm0.02) L^{-2/3}$, consistent with the endpoints
having to advance by $\sim L^{2/3}$, the characteristic
transverse wandering, before a corridor is abandoned.
Since a family switch identifies a mechanism rather than
an event size, we define a genetic DK (GenDK, event $G$)
as the largest avalanche within
$w=\mathrm{round}(L^{2/3}/4)$ steps of a family boundary
(Appendix A).

Genetic and statistical DKs (StatDKs) largely coincide,
but asymmetrically: $\Pr(G|D)=0.992\text{--}0.993$ of StatDKs
are GenDKs, with 95\% occurring exactly at the onset of a
new family, whereas $\Pr(D|G)=0.45\text{--}0.49$ of
GenDKs exceed the StatDK size threshold, since roughly half 
the family switches involve more modest rearrangements.
Figure~\ref{fig:dist}(b) shows that GenDKs are absent
throughout the scale-free range but become the majority
for $s\ge0.28\text{--}0.30$ at all $L$.

To test whether the strong correspondence between
GenDKs and StatDKs arises merely from selecting the
largest avalanche near each family boundary, we
construct a null model by shifting all family
boundaries by the same temporal offset, with
periodic wraparound. The optimal
paths and avalanche sequence remain unchanged.
For 99 different offsets, each at least
$10\lceil L^{2/3}\rceil$ driving steps, we reidentify
GenDKs around these fictitious boundaries.
This preserves the number and temporal spacing of
family boundaries while removing their physical
association with avalanches.
The Jaccard overlap with StatDKs then drops from
$0.45$--$0.49$ to $0.24 \pm 0.02$~\cite{SM}.
Correspondingly, the fraction of StatDKs
classified as GenDKs drops from $99.2\%$ to
$60\%\pm0.02\%$. This confirms that the
near-universal association of StatDKs with family
switches cannot be explained by the selection procedure
alone.

StatDKs occur at rate $(0.58 \pm 0.01)L^{-2/3}$
per driving step, about half the family-switching rate,
yet account for 39\% of the total swept area
(compared with 62\% for GenDKs), independently of $L$.
Thus, as $L$ increases, a vanishing fraction of avalanches
accounts for a finite fraction of the total swept area,
a defining property of DKs~\cite{sornette2009}.
StatDKs also occur more regularly than equally frequent
scale-free avalanches, with coefficients of variation of
inter-event times of $0.6$ versus $0.9$.
The scale-free population itself is cut off near the
same characteristic size $S\sim L^{5/3}$, as its
compensated density falls by half at $s\simeq0.34$
for all $L$~\cite{SM}.
Thus, DKs do not introduce a new size scale;
they arise from a distinct mechanism, namely switching between
families of optimal paths, that dominates the
largest avalanches.

\textit{Shocks and loading.} The KPZ--Burgers correspondence identifies family switches
with shocks~\cite{SM}. In the continuum, the minimal action $M_L(a,b)$ between
endpoints $a$ and $b$ obeys a forced Hamilton--Jacobi
equation, with Burgers velocity $u\propto\partial_b M_L$.
Competing families of optimal paths define action branches
$\mathcal A_i(t)$, whose lower envelope gives the global
minimum $M_L(t,t)=\min_i\mathcal A_i(t)$ (\ref{eq:energy}) as both endpoints
advance ($a=b=t$).
For each smooth branch, endpoint variation gives
\begin{equation}
\frac{d\mathcal A_i}{dt}=p_i(L)-p_i(0),
\label{eq:hj}
\end{equation}
where $p_i$ is the transverse momentum (stiffness times
slope) of the corresponding path at either end.
When two branches cross,
$\mathcal A_1(t^*)=\mathcal A_2(t^*)$, with unequal
derivatives, the global minimum develops a cusp:
a boundary-translation shock~\cite{bec2007,bakhtin2018}.
Under the conditions detailed in the SM, these shocks
correspond to GenDKs~\cite{SM}.

The key to predictability is the progressive loading of
the incumbent family. While its bulk remains pinned,
the advancing endpoints tilt its ends in opposite directions,
$p_1(L)>0>p_1(0)$. By Eq.~\eqref{eq:hj}, its action
increases while that of a competing corridor decreases,
closing their gap over $\sim L^{2/3}$ driving steps.
This suggests a directly observable precursor: the momentum
contrast $p_1(L)-p_1(0)$, approximated by the difference of
the mean slopes at the two ends of the current path,
\begin{equation}
J_t(\ell)=\frac{y_t(L)-y_t(L-\ell)-y_t(\ell)+y_t(0)}
{\ell}, ~ 1\leq\ell\leq L/2 .
\label{eq:tilt}
\end{equation}
The prescribed spatial resolution $\ell=L/8$ is used below;
no model parameters are fitted to obtain this score.
While the bulk remains pinned, $J_t(\ell)$ increases by
$2/\ell$ per driving step and resets at the family switch
[Fig.~\ref{fig:model}(c)].
The competing corridors are separated transversely by
$\sim L^{2/3}$ over a length $\sim L$, producing a
macroscopic avalanche of area $\sim L^{5/3}$.
In contrast, the proof of the $7/5$ law locates the scale-free avalanches: on every scale $r$, the optima fall into a few classes over an end segment of length $r$, and a switch between them sweeps an area $\sim r^{5/3}$ with probability $\sim r^{-2/3}$~\cite{SM}. A scale-free avalanche of size $S$ thus rearranges only an end segment of length $\sim S^{3/5}$: every StatDK reaches the middle half of the path, whereas rearrangements confined to its outer eighths never exceed $s=0.06$~\cite{SM}. Small rearrangements confined near the endpoints
do not interrupt the endpoint-driven increase of
$J_t(\ell)$, whereas system-scale family switches
can produce its abrupt drop.

\begin{figure}[t]
\centering\includegraphics[width=0.8\columnwidth]{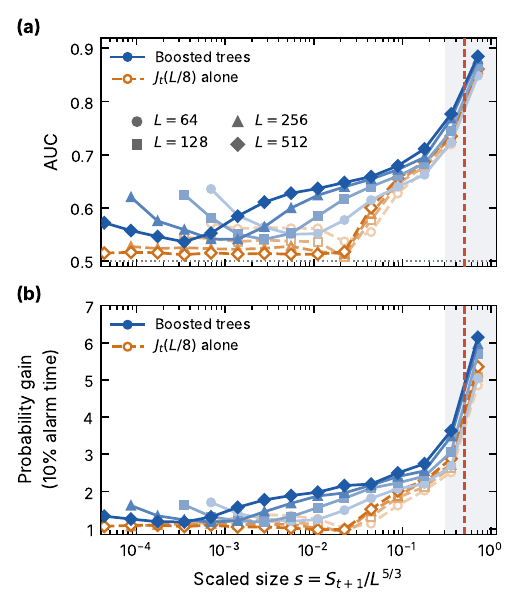}
\caption{Out-of-sample, size-resolved forecasts of the next avalanche in boundary-driven random directed polymers of length $L=64,128,256,512$.
Horizontal axis in both panels: scaled avalanche size $s=S_{t+1}/L^{5/3}$, with points representing separate binary forecasts for logarithmic size intervals of width a factor of two. (a) Test area under the receiver-operating-characteristic curve (AUC; $0.5$ denotes chance) for two forecasting scores: gradient-boosted trees trained on eight path/history descriptors (solid blue curves, filled markers; Appendix B) and the geometric precursor $J_t(L/8)$ [Eq.~\eqref{eq:tilt}] used alone (dashed orange curves, open markers). (b) Test probability gain (event rate during alarms divided by unconditional event rate), with the same color and marker conventions as in panel (a); alarms are declared when the score exceeds the 90th percentile of validation scores. 
Red dashed vertical line: statistical dragon-king (StatDK) threshold $s=1/2$; gray band: $s\gtrsim0.3$, where genetic dragon kings constitute the majority [Fig.~\ref{fig:dist}(b)]. }
\label{fig:sizeres}
\end{figure}

\textit{Forecasting from geometric loading.}
The Hamilton--Jacobi relation~\eqref{eq:hj} motivates
forecasting from the observable $J_t(\ell)$
[Eq.~\eqref{eq:tilt}]: the growing contrast between
opposite end-slopes signals the progressive loading
of the incumbent family before its replacement.
At driving step $t$, we use $J_t(L/8)$, computed
solely from the current optimal path, to forecast
whether the next avalanche $S_{t+1}$ falls within
a specified size interval, or whether a StatDK
occurs within the next $H=5$ driving steps.
We evaluate this theoretically prescribed score
without fitting a forecasting model; independently
trained machine-learning models, using eight
descriptors of the current path and its recent
evolution, provide benchmarks over the same
test periods. All predictors use only information
available up to step $t$.
For each of eight independent disorder realizations
per $L$, the first 50\% of driving steps are used
for training, the next 25\% for validation,
and the final 25\% for out-of-sample testing,
with gaps preventing temporal leakage (Appendix C).
Predictive discrimination is measured by the area
under the receiver-operating-characteristic curve
(AUC; $0.5$ denotes chance), while probability
gain measures the event rate during alarms relative
to its unconditional rate.
Alarm thresholds are set at the 90th percentile
of validation scores, targeting 10\% alarm
time~\cite{molchan1991}.

\textit{Dragon kings versus scale-free avalanches.}
We first test the theoretically derived precursor
$J_t(L/8)$ [Eq.~\eqref{eq:tilt}] alone.
For each factor-two interval of scaled sizes $s$, we
forecast whether the next avalanche falls within that
interval. At the DK scale ($s\geq 1/2$), $J_t(L/8)$
achieves a high out-of-sample AUC $\simeq 0.86$ and
probability gain $4.9$--$5.5$, nearly independently
of $L$ [Fig.~\ref{fig:sizeres}].
In striking contrast, for small scale-free avalanches
($s<1/64$), the AUC excess above chance decreases from
$0.064$ to $0.040$, $0.024$ and $0.014$ for
$L=64,128,256,512$, approximately as $L^{-2/3}$.
Above $s\simeq 0.06$, predictive skill depends mainly
on scaled size and rises sharply where family switches
become prevalent [Fig.~\ref{fig:dist}(b)].

\begin{figure}[t]
\centering\includegraphics[width=0.8\columnwidth]{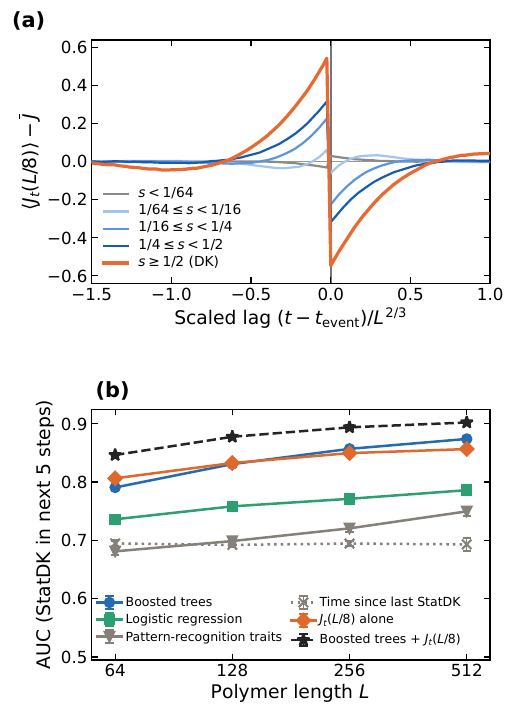}
\caption{Loading and five-step forecast discrimination in boundary-driven random directed polymers (eight disorder realizations per $L$). (a) Event-conditioned mean end-slope contrast $\langle J_t(L/8)\rangle-\overline J$ [Eq.~\eqref{eq:tilt}], centered by its overall mean $\overline J$, versus scaled lag $(t-t_{\mathrm{event}})/L^{2/3}$ for $L=256$, where $t_{\mathrm{event}}$ is the avalanche step. Curves are grouped by event size $s=S/L^{5/3}$.
(b) Test receiver-operating-characteristic area (AUC) for at least one StatDK within the next five driving steps, versus length $L=64,128,256,512$: blue circles, gradient-boosted trees using eight path/history descriptors; green squares, logistic regression; gray downward triangles, pattern-recognition traits; dotted gray crosses, elapsed time since the preceding StatDK; orange diamonds, $J_t(L/8)$ alone; dashed black stars, boosted trees augmented with $J_t(L/8)$. 
}
\label{fig:mech}
\end{figure}

The physical origin of this contrast is confirmed by
event-centered averages [Fig.~\ref{fig:mech}(a)]:
$J_t(L/8)$ progressively increases over $\sim L^{2/3}$
steps before a StatDK and drops abruptly at the switch,
whereas this loading signature disappears for small
avalanches. Consistently, the energy gap between the
current optimum and a macroscopically distinct competing
path closes just before a DK~\cite{SM}. Unlike this gap,
which requires knowledge of the disorder landscape,
$J_t(L/8)$ is directly observable.
The predictive contrast reflects the generating mechanism:
within $1/4\leq s<1/2$, after
matching size distributions, $J_t(L/8)$ discriminates
GenDKs better than other avalanches (AUC $0.74$
versus $0.70$, in 31 of 32 landscapes)~\cite{SM}.
The resolution $\ell=L/8$ was fixed a priori;
$\ell=L/4$ improves AUCs by approximately $0.02$~\cite{SM},
confirming robustness.

\textit{Independent forecasting tests and robustness.}
We next ask whether models trained on other observable
features recover similar prediction differences. Eight
path/history descriptors comprise the optimal energy
$E_t$, rms path width $W_t$, their recent means and slopes,
and two recent-avalanche measures (Appendix B).
Gradient-boosted trees~\cite{friedman2001} are fitted on
the training period and selected on validation data.
In the one-step size-band tests [Fig.~\ref{fig:sizeres}(a,b)],
they attain AUC $0.54$--$0.66$ (gain $1.2$--$2.2$)
throughout the scale-free range, versus AUC
$0.85$--$0.88$ (gain $5.0$--$6.1$) near the DK scale.
For a StatDK within five steps, test AUC rises from
$0.79$ at $L=64$ to $0.87$ at $L=512$, and alarms
occupying about 10\% of the time precede 67--77\%
of StatDKs. None of 99 shifted-label controls matches
the observed AUC in 288 landscape/target/method
comparisons~\cite{SM}.

The five-step comparison [Fig.~\ref{fig:mech}(b)] shows
that $J_t(L/8)$ alone attains AUC $0.81$--$0.86$,
against $0.69$ for a simple clock measuring time since
the previous StatDK. Logistic regression and interpretable
pattern-recognition traits~\cite{gelfand1976} provide
additional, generally weaker forecasts~\cite{SM}.
Combining the physical score with the eight descriptors
increases the AUC to $0.85$--$0.90$ for predicting
at least one StatDK within the next five driving steps,
and to $0.90$--$0.91$ for predicting a StatDK at the
very next step. Thus, the loading
precursor provides information complementary to other
observables. At matched avalanche sizes, boosted trees show
little difference in predictive skill between GenDKs
and other avalanches (AUC $0.76$ versus $0.75$,
with higher GenDK skill in 21 of 32 landscapes),
unlike the stronger contrast obtained with
$J_t(L/8)$ ($0.74$ versus $0.70$,
in 31 of 32 landscapes)~\cite{SM}.

\textit{Discussion.}
Our results reveal a route to predicting extreme events
that does not rely on critical slowing down
~\cite{scheffer2009} or direct observation of the
configuration that will replace the incumbent.
In systems governed by competing global minimizers,
a transition can occur not because the incumbent loses
stability, but because another configuration becomes
energetically favorable. Yet the progressive loading
of the incumbent can provide an observable warning of
this impending replacement.
This mechanism-based predictability gives a concrete
realization of the dragon-king hypothesis
~\cite{sornette2002} and suggests analogous precursors
for fault-spanning earthquakes
~\cite{schwartz1984,li2025dkearthquakes,sornette2026rupture},
the final failure of finite samples~\cite{alava2006},
and large shocks in Burgers turbulence~\cite{bec2002}.
Whether reliable precursors exist in these systems
remains to be established.

Crucially, DKs are defined relative to the size $L$
of the interacting system, making the identification
of that system essential for their detection and prediction.
When catalogs pool domains whose lengths follow a
power-law distribution $P(L)\propto L^{-(1+\sigma)}$,
their characteristic avalanche sizes scale as
$S_m\sim L^{5/3}$, and the pooled avalanche density
follows $p(S)\propto S^{-(1+\mu+3\sigma/5)}$
~\cite{sornette1991}.
The resulting power law can conceal the DK shoulder,
even though a constant fraction of events at each size
are DKs relative to their own domains~\cite{SM}.
Thus, the absence of a visible DK excess in an aggregate
catalog does not imply its absence: identifying the
relevant system scale is essential for detecting
and forecasting DKs.

\begin{acknowledgments}
This work is partially supported by the National Natural Science Foundation of China (Grant Nos. T2350710802 and 42604118) and the Center for Computational Science and Engineering at Southern University of Science and Technology. 
\end{acknowledgments}

\section*{End Matter}

\textit{Appendix A: Simulations and dragon-king selection.}
Site energies are generated by a counter-based hash of (seed, $x$, $y$), so a site revisited at a later driving step carries the same energy.
At step $t$, the optimum is sought among all directed paths joining $(0,t)$ to $(L,t)$, i.e., in the diamond $|y-t|\le\min(x,L-x)$, without further confinement, through the forward recursion $D_t(x,y)=\eta(x,y)+\min_{d\in\{-1,0,1\}}D_t(x-1,y-d)$ with $D_t(0,t)=\eta(0,t)$, followed by backtracking from $(L,t)$; $E_t=D_t(L,t)$ sums the energies of the $L+1$ visited sites.
Continuous disorder makes the optimum almost surely unique, and no inversion $y_t(x)<y_{t-1}(x)$ occurred in $8.4\times10^{6}$ transitions.
Because each landscape is explored sequentially, successive avalanches are dependent; the eight independent landscapes per $L$ are therefore the replicates for all confidence intervals.

Family boundaries are identified by comparing lattice edges in fixed landscape coordinates.
The GenDK of a boundary is searched within $w=\mathrm{round}(L^{2/3}/4)$ driving steps on either side of it ($w=4$, 6, 10 and 16 for $L=64$, 128, 256 and 512) because the largest rearrangement of a family switch need not occur at the very step where the last shared edge disappears: $88\%$ of GenDKs do, but $7$--$8\%$ occur a few steps earlier and $4\%$ a few steps later.
Scaling $w$ with $L^{2/3}$, the natural time scale of family renewal, makes the window a fixed fraction of the mean family lifetime $\simeq0.8L^{2/3}$ at every $L$.
Without a window ($w=0$), $\Pr(G|D)=0.95$--$0.96$; with $w=L^{2/3}/4$ it is $0.992$--$0.993$, and doubling $w$ raises it only to $0.996$, so the window recovers the few dragon kings slightly displaced from their boundary without changing the classification~\cite{SM}.
Because the windows of neighboring boundaries can overlap, each avalanche is assigned to its nearest boundary (ties to the earlier one), so that no avalanche is selected for two boundaries; boundaries whose window is not fully observed are discarded, and ties in size are broken by distance to the boundary, then chronologically.
GenDK labels are used only as forecast targets, never as inputs.
The SM also reports the sensitivity to the StatDK threshold and to a weaker family rule, in which a new family starts whenever two consecutive paths share no edge.

\textit{Appendix B: Descriptors of the trained models.}
The eight descriptors of Table~\ref{tab:descriptors} summarize the energy and geometry of the incumbent path, their short-term evolution, and recent avalanche activity, using only the record of optimal paths and avalanche sizes up to and including step $t$.
They use a window of $q=5$ steps, equal to the forecast horizon and short compared with the mean family lifetime $\simeq0.8L^{2/3}$ (13--51 steps for $L=64$--$512$).
The first six follow the loading of the incumbent family.
While its bulk stays pinned, the advancing endpoints stretch the path, increasing $W_t$, and raise its action [Eq.~\eqref{eq:hj}], increasing $E_t$~\cite{SM}; the trailing means suppress lattice-scale fluctuations, and the slopes measure the loading rate.
The last two measure recent rearrangement activity.
The fixed reference size $S=30$ (lattice-area units) is exceeded by 26--28\% of all avalanches at every $L$, so $F_t$ is the recent frequency of non-minimal rearrangements; $V_t$ is their typical log-size, insensitive to a single large event.
Both reveal a short quiescence before DKs: one step before a StatDK, $F_t$ averages $0.19$--$0.23$ instead of $0.26$--$0.28$.
In removal tests, the width group carries the most information: removing it lowers the five-step StatDK AUC by $0.08$--$0.12$, against $0.02$--$0.04$ for the energy group and $0.01$--$0.03$ for the activity group~\cite{SM}.
$J_t$ is not one of the eight descriptors; it is added to them only in the combined model of Fig.~\ref{fig:mech}(b).

\begin{table}
\caption{Descriptors used by the trained models, computed over the last $q=5$ driving steps $t-k$, $k=0,\ldots,q-1$, with $Z=E$ or $W$ and $c_k=(q-1)/2-k$, so that slopes are positive when $Z$ increases toward step $t$. The rms width is taken about the mean height of the path.}
\label{tab:descriptors}
\begin{ruledtabular}
\begin{tabular}{lll}
Symbol & Definition & Tracks\\
\hline
$E_t$ & optimal energy, Eq.~\eqref{eq:energy} & incumbent action\\
$W_t$ & rms width of $y_t(x)$ & path stretching\\
$\overline Z_t$ & $\frac1q\sum_k Z_{t-k}$ & smoothed state\\
$\beta_{Z,t}$ & $\sum_k c_kZ_{t-k}/\sum_k c_k^2$ & loading rate\\
$V_t$ & $\frac1q\sum_k\ln(1+S_{t-k})$ & recent size\\
$F_t$ & $\frac1q\sum_k\ind[S_{t-k}\ge30]$ & recent frequency\\
\end{tabular}
\end{ruledtabular}
\end{table}

\textit{Appendix C: Forecast protocol.}
Each landscape is split into training $[0,T/2)$, validation $[T/2,3T/4)$ and test $[3T/4,T)$ periods, $T=2^{18}$.
Within a period $[a,b)$, forecasts are issued at times $a+g+3w+q\le t<b-g-3w-H$, the same for all methods and targets. Here $g=\lceil L^{2/3}\rceil$, of the order of a family lifetime, is a gap that decorrelates successive periods; $q=5$ keeps the descriptor window (Appendix B) and $H=5$ the forecast horizon inside the period; and $3w$, with $w$ the GenDK search radius of Appendix A, ensures that every GenDK label needed for a target is computed from data of the same period, since it depends on a boundary within $w$ steps, on that boundary's window of half-width $w$, and on neighboring boundaries whose windows overlap it.

\emph{Targets.}
A five-step target at time $t$ is the occurrence of at least one target event at steps $t+1,\ldots,t+H$, the target event being a StatDK ($D$), a GenDK ($G$), or an avalanche that is both. A size-resolved target is the event $S_{t+1}\in[2^{k},2^{k+1})L^{5/3}$, $k=-15,\ldots,0$; bands with fewer than 100 events in the training or test period are discarded.

\emph{Models.}
Gradient-boosted trees use the logistic loss, 200 trees, learning rate $0.05$, leaf-wise growth with 7, 15 or 31 leaves selected by validation AUC (15 leaves for the size-band targets and for the combined model), at least 64 observations per leaf, an $L_2$ leaf penalty of 1, and 63 quantile bins per input; they are refitted for every landscape and target.
For $J_t(L/8)$ only the orientation of the score is chosen: by Eq.~\eqref{eq:hj} for DK targets, and on the training period for size bands.
Logistic regression and pattern-recognition traits are specified in the SM.

\emph{Evaluation.}
AUC counts tied scores as one half.
A StatDK is counted as anticipated when an alarm is raised at least once at the $H$ issue times preceding it; only StatDKs whose $H$ preceding times are all test issue times are counted.
In the label-shift control, the test scores are kept fixed and the test labels are shifted circularly by 99 offsets of at least $10\lceil L^{2/3}\rceil$ steps.
In the size-matched comparison, positives that are not GenDKs are reweighted to the size histogram of the GenDK positives (eight logarithmic bins per octave), and both sets are ranked against the same negatives.

\clearpage
\onecolumngrid
\clearpage
\setcounter{section}{0}
\setcounter{subsection}{0}
\setcounter{equation}{0}
\setcounter{figure}{0}
\setcounter{table}{0}
\setcounter{theorem}{0}
\setcounter{proposition}{0}
\setcounter{lemma}{0}
\setcounter{corollary}{0}
\setcounter{page}{1}
\renewcommand{\thepage}{S\arabic{page}}
\renewcommand{\thesection}{S\arabic{section}}
\renewcommand{\theequation}{S\arabic{equation}}
\renewcommand{\thefigure}{S\arabic{figure}}
\renewcommand{\thetable}{S\arabic{table}}
\renewcommand{\thetheorem}{S\arabic{theorem}}
\renewcommand{\theproposition}{S\arabic{proposition}}
\renewcommand{\thelemma}{S\arabic{lemma}}
\renewcommand{\thecorollary}{S\arabic{corollary}}
\renewcommand{\theHsection}{supp.\arabic{section}}
\renewcommand{\theHsubsection}{supp.\arabic{section}.\arabic{subsection}}
\renewcommand{\theHequation}{supp.\arabic{equation}}
\renewcommand{\theHfigure}{supp.\arabic{figure}}
\renewcommand{\theHtable}{supp.\arabic{table}}
\setcounter{secnumdepth}{2}
\setcounter{tocdepth}{2}
\begin{center}
  {\large\bfseries Supplemental Material for\\[4pt]
  ``\papertitle''\par}
  \vspace{1.5em}
  {\normalsize Didier Sornette$^{1}$ and Davide Zaccagnino$^{1,2}$\par}
  \vspace{0.5em}
  {\small $^{1}$Institute of Risk Analysis, Prediction and Management (Risks-X),
  Academy for Advanced Interdisciplinary Studies,\\
  Southern University of Science and Technology, Shenzhen 518055, China\par}
  {\small $^{2}$Istituto Nazionale di Geofisica e Vulcanologia,
  Via di Vigna Murata 605, 00143 Rome, Italy\par}
\end{center}
\phantomsection\label{sm:title}
\addtocontents{toc}{\protect\RDPStartSMContents}
\begingroup
  \RDPshowSMtocfalse
  \let\RDPsavedcontentsline\contentsline
  \def\contentsline#1#2#3#4{%
    \ifRDPshowSMtoc\RDPsavedcontentsline{#1}{#2}{#3}{#4}\fi}
  \tableofcontents
\endgroup

\section{Model and exact properties}
\label{sm:model}

\subsection{Optimization}
The polymer occupies lattice sites $(x,y)$, $x=0,\ldots,L$, $y\in\mathbb Z$, with steps $y(x+1)-y(x)\in\{-1,0,1\}$. Independent site energies $\eta(x,y)\sim\mathrm{Unif}[0,1]$ are drawn once and reused whenever a site is revisited. At driving step $t$ both endpoints are at height $t$, and the admissible paths, all directed paths joining $(0,t)$ to $(L,t)$, occupy the diamond $|y-t|\le\min(x,L-x)$. The accumulated minimum energy obeys
\begin{equation}
D_t(x,y)=\eta(x,y)+\min_{d\in\{-1,0,1\}}D_t(x-1,y-d),\qquad D_t(0,t)=\eta(0,t),
\label{sm:recursion}
\end{equation}
with $D_t(0,y\ne t)=+\infty$; backtracking the minimizing predecessors from $(L,t)$ yields the optimum $y_t(x)$ and $E_t=D_t(L,t)$. The rms width is $W_t=[(L+1)^{-1}\sum_x(y_t(x)-\bar y_t)^2]^{1/2}$, with $\bar y_t$ the mean height. A path visits one site per column, so distinct paths visit distinct site sets; for continuous disorder the optimum between any two sites is therefore almost surely unique.

\subsection{Non-crossing of successive optima}
\label{sm:noncross}
Let $P$ and $P'$ be the optima for endpoint heights $t-1$ and $t$, and suppose that $P'$ dips below $P$ somewhere. Because the endpoints of $P'$ lie above those of $P$, the two paths must either share a site or cross through a pair of opposite diagonal edges between two columns; in the latter case the four vertices can be reconnected by the two permitted horizontal edges without changing the set of visited sites. Exchanging the segments of $P$ and $P'$ between two consecutive intersections produces two admissible paths with the endpoints of $P$ and $P'$ and the same total energy $E[P]+E[P']$. Unless both exchanged paths are degenerate with the originals (probability zero), one of the originals is not optimal, a contradiction. Hence $y_t(x)\ge y_{t-1}(x)$ for all $x$, and the area $S_t$ of Eq.~(2) of the Letter is non-negative. No inversion occurred in the $8.4\times10^6$ simulated transitions.

\subsection{Sum rule, exponent and dragon-king weight}
Writing $y_t(x)=t+z_t(x)$ with $|z_t(x)|\le\min(x,L-x)$ and summing Eq.~(2) of the Letter over $t=1,\ldots,T$,
\begin{equation}
\sum_{t=1}^{T}S_t=\sum_{x=0}^{L}w_x\left[y_T(x)-y_0(x)\right]=LT+\sum_{x}w_x\left[z_T(x)-z_0(x)\right],
\end{equation}
so that $\langle S\rangle=L+O(L^{5/3}/T)$ exactly, for any disorder distribution. If $p_L(S)\simeq A S^{-\tau}$ for $1\lesssim S\lesssim S_c$ with $S_c\propto L^{1+\zeta}$ and $1<\tau<2$, then $\langle S\rangle\propto S_c^{2-\tau}$, and the sum rule gives $\tau=2-1/(1+\zeta)=7/5$ for the KPZ wandering exponent $\zeta=2/3$~\cite{supp:jogi1998,supp:huse1985,supp:kardar1987}. A population of events of size $\propto L^{1+\zeta}$ occurring at rate $\propto L^{-\zeta}$ contributes $\propto L$ to $\langle S\rangle$, i.e., a finite, $L$-independent fraction of the sum rule. This scaling argument presupposes a power law; Sec.~\ref{sm:proof} replaces it by two-sided bounds. Table~\ref{tab:scaling} verifies these predictions.

\begin{table}[h]
\caption{Exact and scaling properties, means over eight landscapes ($T=2^{18}$ each). $\tau_{\rm eff}$: least-squares slope of $\ln p_L$ versus $\ln S$ for $5\le S\le0.02L^{5/3}$; JS98: finite-size law $7/5-2.9L^{-2/3}$ of Ref.~\cite{supp:jogi1998}. Family and StatDK rates are per driving step. Area fractions: share of $\sum_tS_t$ carried by StatDKs and by GenDKs. $s_{1/2}$: value of $s=S/L^{5/3}$ at which half of the avalanches are GenDKs. $s_0$: value of $s$ at which the compensated density of non-GenDK avalanches falls to half its plateau. $q_{99}$: 99th percentile of $S$ among non-GenDK avalanches; ``pure'': the same for $p\propto S^{-7/5}$ on $1\le S\le0.35L^{5/3}$. CV: coefficient of variation of inter-event times for StatDKs and for the same number of the largest avalanches with $s<1/8$, and of family lifetimes.}
\label{tab:scaling}
\begin{ruledtabular}
\begin{tabular}{lcccc}
 & $L=64$ & $L=128$ & $L=256$ & $L=512$\\
\hline
$\langle S\rangle/L$ & 1.0000 & 1.0000 & 1.0000 & 1.0000\\
$\tau_{\rm eff}$ & 1.19 & 1.30 & 1.33 & 1.35\\
JS98 $7/5-2.9L^{-2/3}$ & 1.22 & 1.29 & 1.33 & 1.35\\
family rate $\times L^{2/3}$ & 1.22 & 1.24 & 1.25 & 1.26\\
mean family lifetime$/L^{2/3}$ & 0.82 & 0.81 & 0.80 & 0.80\\
StatDK rate $\times L^{2/3}$ & 0.60 & 0.58 & 0.57 & 0.57\\
area fraction, StatDKs & 0.40 & 0.39 & 0.38 & 0.38\\
area fraction, GenDKs & 0.62 & 0.61 & 0.61 & 0.61\\
$s_{1/2}$ & 0.30 & 0.29 & 0.29 & 0.28\\
$s_0$ (non-switch cutoff) & 0.37 & 0.34 & 0.33 & 0.33\\
$q_{99}/L^{4/3}$ & 1.15 & 1.23 & 1.26 & 1.20\\
$q_{99}/L^{4/3}$, pure & 1.12 & 1.23 & 1.26 & 1.18\\
CV, StatDK inter-event times & 0.58 & 0.60 & 0.61 & 0.60\\
CV, matched scale-free events & 0.91 & 0.91 & 0.91 & 0.92\\
CV, family lifetimes & 0.45 & 0.46 & 0.46 & 0.47\\
\end{tabular}
\end{ruledtabular}
\end{table}

\emph{A single scale.} The GenDK fraction reaches $1/2$ at $s_{1/2}\simeq0.29$ for all $L$ (Fig.~2(b) of the Letter). Where does the scale-free population itself end? Ref.~\cite{supp:jogi1998} placed the end of the clean power law at $S_{\rm up}\sim W^{4/3}$ and the bump at $W^{5/3}$. The compensated density $s^{7/5}L^{7/3}p_L$ of the non-GenDK avalanches is flat in the scale-free range and falls to half its plateau at the same $s_0$ for all $L$ (Table~\ref{tab:scaling}): its cutoff scales as $L^{5/3}$. Order statistics mislead here. The 99th percentile $q_{99}$ of these avalanches grows as $L^{4/3}$ over our range, but a pure $S^{-7/5}$ law normalized at $S=1$ and cut at $0.35L^{5/3}$ gives the same values (row ``pure''): the apparent $L^{4/3}$ follows from the normalization at small $S$, not from a second cutoff. A single scale $L^{5/3}$ governs both populations, in agreement with Theorem~\ref{thm:main}; DKs differ from scale-free avalanches by their mechanism, not by an additional length scale.

\section{Rigorous bounds on the avalanche-size tail}
\label{sm:proof}
Reference~\cite{supp:jogi1998} derived the power law exponent $\tau=7/5$ (there $\mu=\tau-1=2/5$) 
of the probability density function of avalanche sizes from a hierarchical scaling argument. Quasi-degenerate optima were postulated to form self-similar nested families with transverse widths set by the wandering exponent $2/3$. Transitions within this hierarchy produced the power law up to $S\sim L^{5/3}$ ($W^{5/3}$ in their notation), and transitions between distinct optimal states separated by $\sim L^{2/3}$ produced the largest events, as confirmed by transfer-matrix simulations. That argument, like the sum rule of Sec.~\ref{sm:model}, presupposes the scale invariance it predicts. Here we derive it instead. From four structural properties of the optima and two quantitative estimates of the KPZ class, we prove $c\,s^{-2/5}\le\Pr(S\ge s)\le C\,s^{-2/5}$ uniformly in $L$ up to $\varepsilon L^{5/3}$. The proof also makes the hierarchy explicit, and longitudinal. A family of level $r$ is a set of consecutive optima that coincide at distance $\sim r$ from a driven end. Switches between such families sweep $\sim r^{5/3}$ with probability $\sim r^{-2/3}$ per step, and DKs are the switches at level $r\sim L$. We thus prove the cumulative tail $\PP(S\ge s)\asymp s^{-2/5}$ from four structural properties of the optima and two quantitative estimates of the KPZ class. The estimates are theorems for exponential last-passage percolation (LPP), for which the result is therefore unconditional (Proposition~\ref{prop:lpp}). For the lattice RDP of the Letter, they are expected from universality; the first is checked numerically in Sec.~\ref{sm:check}.

\subsection{Setting and result}
Let $\delta_t(x)=y_t(x)-y_{t-1}(x)$, so that $S_t=\sum_xw_x\delta_t(x)$, and let $\rho(x)=\min(x,L-x)$ be the distance to the nearer endpoint. We use:
\begin{itemize}
\item[(H1)] \emph{Ordering:} $\delta_t(x)\ge0$ (Sec.~\ref{sm:noncross}).
\item[(H2)] \emph{Uniqueness:} almost surely the optimum between any two sites is unique, and the restriction of an optimum to $[x_1,x_2]$ is the optimum between its sites at $x_1$ and $x_2$. Consequently, if $\delta_t(x_1)=\delta_t(x_2)=0$, then $\delta_t(x)=0$ for all $x\in[x_1,x_2]$.
\item[(H3)] \emph{Stationarity:} the law of the landscape is invariant under $y\to y+1$, so $\{y_t(x)-t\}_x$ is stationary in $t$. In particular, $\EE\,\delta_t(x)=1$, $\EE S_t=\sum_xw_x=L$, and the law of $S_t$ does not depend on $t$; we write it as $S$.
\item[(H4)] \emph{Reflection:} $x\to L-x$ leaves the law invariant.
\end{itemize}
and two estimates, with constants independent of $L$:
\begin{itemize}
\item[(A)] \emph{Activity:} $p_L(x)\equiv\PP[\delta_t(x)>0]\le C_A\,\rho(x)^{-2/3}$ for $\rho(x)=\min(x,L-x)\ge1$.
\item[(B)] \emph{Transverse fluctuations near an end:} for $1\le T\le L/2$ and $a>0$, $\PP\big[\max_{0\le x\le T}|y_t(x)-t|>aT^{2/3}\big]\le\varphi(a)$, with $\varphi(a)\to0$ as $a\to\infty$.
\end{itemize}
Note that $\delta_t(0)=\delta_t(L)=1$, so $S_t\ge1$.

\begin{theorem}\label{thm:main}
Assume (H1)--(H4), (A) and (B). There exist $c,C,\varepsilon,s_0>0$ independent of $L$ such that, for all sufficiently large $L$,
\begin{equation}
c\,s^{-2/5}\le\PP(S\ge s)\le C\,s^{-2/5},\qquad s_0\le s\le\varepsilon L^{5/3}.
\label{sm:thm}
\end{equation}
The upper bound holds for all $s\ge2$ and all $L$.
\end{theorem}
These are bounds on the cumulative tail, i.e., $\tau=7/5$ up to constants; they do not imply the density asymptotics $p(S)\simeq AS^{-7/5}$.

Exponential last-passage percolation (LPP) is the zero-temperature directed polymer of probability theory. Independent weights $\omega_z\sim\mathrm{Exp}(1)$ sit on the sites of $\mathbb Z^2$, and the last-passage time $G(u,v)=\max_\gamma\sum_{z\in\gamma}\omega_z$ is maximized over up-right paths $\gamma$ from $u$ to $v$; the maximizing path, or geodesic, is the analog of our optimal polymer. It differs from the RDP of the Letter only in microscopic details: it maximizes rather than minimizes (equivalently $\eta=-\omega$), it uses up-right steps instead of the three steps $\{-1,0,1\}$, and its weights are exponential rather than uniform. In the rotated coordinates $x=i+j$, $y=(j-i)/2$, translating both endpoints by $(-1,1)$ is exactly our drive, and the swept area is our avalanche size $S$. Both models belong to the KPZ universality class, with wandering $L^{2/3}$ and energy fluctuations $L^{1/3}$. The difference that matters is solvability: with exponential weights, LPP maps onto the totally asymmetric exclusion process, and its fluctuations are known exactly~\cite{supp:johansson2000}. On this basis, coalescence and transverse-fluctuation estimates of the kind required by (A) and (B) have been proved~\cite{supp:zhang2020,supp:balazs2026}. No comparable results exist for the three-step lattice with uniform energies. The proof below uses solvability only through (A) and (B); everything else rests on ordering, uniqueness, stationarity and reflection, which hold for both models. LPP thus serves as the exactly solvable member of the class in which the result is a theorem, while for the RDP it holds conditionally on (A) and (B), and (A) is checked numerically in Sec.~\ref{sm:check}.

\begin{proposition}[Exponential LPP]\label{prop:lpp}
Let $\omega_z$, $z\in\mathbb Z^2$, be i.i.d.\ $\mathrm{Exp}(1)$, and let $\Gamma_t$ be the almost surely unique up-right path maximizing $\sum_{z\in\Gamma}\omega_z$ from $(-t,t)$ to $(N-t,N+t)$. In the coordinates $x=i+j\in\{0,\ldots,2N\}$ and $y=(j-i)/2$, $\Gamma_t$ is a directed path $y_t(x)$ with steps $\pm1/2$ and $y_t(0)=y_t(2N)=t$; set $L=2N$. Then (H1)--(H4), (A) and (B) hold, so Theorem~\ref{thm:main} holds for exponential LPP.
\end{proposition}
\begin{proof}
(H1) follows from planarity and uniqueness, (H2) from the continuity of the weights, (H3) from the invariance of the law under the shift $(i,j)\to(i-1,j+1)$, which maps $\Gamma_t$ to $\Gamma_{t+1}$, preserves $x$ and raises $y$ by one, and (H4) from rotation by $\pi$.
(A): Proposition~2.6 of Ref.~\cite{supp:zhang2020} states that there are $C,r_0$ such that, for $r>r_0$, $s>3r/2$ and $md,|a|,|b|<r^{2/3}$, the geodesics $\Gamma_i$ from $(a+id,-a-id)\in\mathbb L_0$ to $(\lfloor s/2\rfloor+b+id,\lceil s/2\rceil-b-id)\in\mathbb L_s$, $i=0,\ldots,m$, satisfy $\EE|\mathbb L_r\cap\bigcup_i\Gamma_i|<C$, where $\mathbb L_r=\{z:z_1+z_2=r\}$. Take $a=b=0$, $d=1$, $s=2N$ and $m=\lceil r^{2/3}\rceil-1$; then $\Gamma_i=\Gamma_{-i}$ in our notation. By ordering, the number of distinct points on $\mathbb L_r$ equals one plus the number of neighboring pairs that differ there, so by (H3) its expectation is $1+m\,p_L(r)$~\cite{supp:zhang2020}. Hence $p_L(x)\le C'x^{-2/3}$ for $r_0<x\le N$, and (H4) gives the other half; small $x$ are absorbed into $C_A$.
(B): Proposition~2.1(ii) of Ref.~\cite{supp:balazs2026} bounds the probability that the geodesic from $\mathbf 0$ to $(n,n)$ deviates from the diagonal by $\ell T^{2/3}$ in the coordinate $z_1-z_2$ over levels $0\le z_1+z_2\le T\le2n$ by $C e^{-c\ell^3}$. With $n=N$ and $y-t=-(z_1-z_2)/2$ after translation, this is (B) with $\varphi(a)=Ce^{-8ca^3}$.
\end{proof}

\subsection{A multiplicity-to-area lemma}
\begin{lemma}[deterministic]\label{lem:mult}
Let $\gamma_0\le\gamma_1\le\cdots\le\gamma_m$ be pointwise ordered paths on a column interval $I$, let $M$ be the number of distinct restrictions $\gamma_i|_I$, and let $A_i=\sum_{x\in I}[\gamma_{i+1}(x)-\gamma_i(x)]$. If $\Sigma\equiv\sum_{x\in I}[\gamma_m(x)-\gamma_0(x)]>0$, then $M\ge2$ and $\max_iA_i\ge\Sigma/(M-1)$.
\end{lemma}
\begin{proof}
If $\gamma_i|_I=\gamma_j|_I$ with $i<j$, ordering forces every intermediate restriction to be equal as well, so equal restrictions form contiguous blocks of indices, and exactly $M-1$ neighboring pairs have $A_i>0$. Telescoping gives $\sum_iA_i=\Sigma$.
\end{proof}
Many ordered optima that span a large total area but fall into few distinct classes must therefore concentrate the area in a few large jumps. This is the rigorous core of the family picture: a class is a family, and a jump between classes is a family switch.

\subsection{Upper bound}
Decompose $S=1+\sum_{j\ge0}B_j$, with $B_j=\sum_{x:\,r\le\rho(x)<2r}\delta(x)$ and $r=2^j$. By (H3), $\EE B_j\le2r$. By (H2), $B_j>0$ requires $\delta>0$ at one of the at most four boundary columns of its blocks, all with $\rho\ge r$, so (A) gives $\PP(B_j>0)\le4C_Ar^{-2/3}$. Let $s\ge2$, $R=s^{3/5}$ and $a_j=c_0\min\{(r/R)^{1/2},(R/r)^{1/2}\}$, with $c_0=1/14$ so that $\sum_ja_j\le1/2$. If $S\ge s$, then $\sum_jB_j\ge s/2\ge s\sum_ja_j$, so $B_j\ge a_js$ for some $j$. Markov's inequality for $r\le R$ and (A) for $r>R$ give
\begin{equation}
\PP(S\ge s)\le\sum_{r\le R}\frac{\EE B_j}{a_js}+\sum_{r>R}\PP(B_j>0)
\le\frac{2\sqrt R}{c_0\,s}\sum_{r\le R}\sqrt r+4C_A\sum_{r>R}r^{-2/3}
\le C\left(\frac Rs+R^{-2/3}\right)=2C\,s^{-2/5}.
\label{sm:upper}
\end{equation}
No independence between avalanches is assumed. The same argument bounds the depth $\lambda_t=\max\{\rho(x):\delta_t(x)>0\}$ of the rearrangement: $\lambda_t\ge r$ requires $\delta_t(r)>0$ or $\delta_t(L-r)>0$, so $\PP(\lambda\ge r)\le2C_Ar^{-2/3}$.

\subsection{Lower bound}
Fix $r$ with $2r\le L/2$, let $I=[\lceil2r/3\rceil,\lfloor4r/3\rfloor]$, so that $|I|\ge r/2$ for $r\ge6$, and consider the $m+1$ consecutive optima $y_{t+i}$, $i=0,\ldots,m$, with $m=\lceil Kr^{2/3}\rceil$.

\emph{Spread.} Choose $a$ with $\varphi(a)\le1/16$ and $K\ge2^{8/3}a$. By (B) with $T=2r$, with probability at least $7/8$ the extremal optima satisfy $|y_{t+i}(x)-t-i|\le a(2r)^{2/3}$ for $x\le2r$, $i\in\{0,m\}$. Then $y_{t+m}(x)-y_t(x)\ge m-2^{5/3}ar^{2/3}\ge(K/2)r^{2/3}$ on $I$, and $\Sigma\ge(K/4)r^{5/3}$.

\emph{Few classes.} Let $x_{1,2}$ be the end columns of $I$. By (H2), $y_{t+i}|_I$ is determined by the pair $[y_{t+i}(x_1),y_{t+i}(x_2)]$, which is non-decreasing in $i$ in both entries by (H1). The number $M$ of distinct restrictions therefore satisfies $M-1\le\#\{i:\delta_{t+i}(x_1)>0\}+\#\{i:\delta_{t+i}(x_2)>0\}$, with $1\le i\le m$. By (H3) and (A), $\EE(M-1)\le m[p_L(x_1)+p_L(x_2)]\le B_K\equiv6C_AK$, so that $\PP(M\ge h)\le1/8$ for $h=\max(3,1+\lceil8B_K\rceil)$.

\emph{Concentration.} With probability at least $3/4$ both events hold. Lemma~\ref{lem:mult} then yields some $i$ with $\sum_{x\in I}\delta_{t+i+1}(x)\ge(K/4)r^{5/3}/(h-2)\equiv a_0r^{5/3}$, and $S_{t+i+1}$ is at least this sum by (H1). The union bound and (H3) give
\begin{equation}
\frac34\le\PP\Big(\bigcup_{i=1}^{m}\{S_{t+i}\ge a_0r^{5/3}\}\Big)\le m\,\PP(S\ge a_0r^{5/3}),
\qquad\text{so}\qquad
\PP(S\ge a_0r^{5/3})\ge\frac{3}{4m}\ge\frac{3}{8K}\,r^{-2/3}.
\label{sm:lower_r}
\end{equation}
For $s_0\le s\le\varepsilon L^{5/3}$, take $r=\lceil(s/a_0)^{3/5}\rceil$. Then $a_0r^{5/3}\ge s$; $s_0$ large makes $r$ large enough for the steps above; $\varepsilon$ small ensures $2r\le L/2$. By monotonicity, $\PP(S\ge s)\ge c\,s^{-2/5}$. $\square$

\emph{Physical reading.} On every scale $r\le L/4$, the $\sim Kr^{2/3}$ consecutive optima whose endpoints sweep the wandering width fall into $O(1)$ classes on a slab of length $\sim r$ next to an end. Their total area $\sim r^{5/3}$ is therefore carried by $O(1)$ switches among $\sim r^{2/3}$ steps, each with probability $\sim r^{-2/3}$. The scale-free tail is the superposition over $r$ of such end-segment family switches, with $\PP(\lambda\ge r)\sim r^{-\zeta}$ and $S\sim\lambda^{1+\zeta}$, hence $\tau-1=\zeta/(1+\zeta)=2/5$, the sum-rule value. DKs are the switches that reach the bulk, $r\sim L$.

\subsection{Consequences}
\begin{corollary}\label{cor:cons}
Under the assumptions of Theorem~\ref{thm:main}:
(i) for every $\theta>0$, $\PP(S\ge\theta L^{5/3})\le C\theta^{-2/5}L^{-2/3}$, with the matching lower bound $c\,\theta^{-2/5}L^{-2/3}$ for $\theta\le\varepsilon$;
(ii) $\EE[S;S<\delta L^{5/3}]\le2+\tfrac53C\delta^{3/5}L$, so avalanches with $S\ge\delta L^{5/3}$ carry at least a fraction $1-\tfrac53C\delta^{3/5}-2/L$ of the swept area $\EE S=L$;
(iii) $\PP(\lambda\ge r)\le2C_Ar^{-2/3}$, and rearrangements that reach the bulk, $\lambda\ge L/6$, while sweeping $S\ge a_0(L/4)^{5/3}$, occur with probability at least $c\,L^{-2/3}$ per step.
\end{corollary}
\begin{proof}
(i) is Eq.~\eqref{sm:thm} at $s=\theta L^{5/3}$, using the upper bound for all $s$. (ii) follows from $\EE[S;S<u]\le\int_0^u\PP(S\ge v)\,dv$. (iii) follows from Eq.~\eqref{sm:lower_r} with $r=L/4$, because the concentrating avalanche moves columns in $I\subset[L/6,L/3]$.
\end{proof}
These statements are the rigorous counterparts of the measured StatDK rate $(0.57\text{--}0.60)L^{-2/3}$, the finite area fraction carried by DKs (Table~\ref{tab:scaling}), the family renewal rate $\propto L^{-2/3}$, and the absence of a second cutoff below $L^{5/3}$ (Sec.~\ref{sm:model}).

\subsection{Numerical check in the lattice RDP}
\label{sm:check}
For the RDP, (H1)--(H4) hold (Sec.~\ref{sm:model}); (B) is the standard KPZ transverse-fluctuation bound, and (A) is the lattice analog of the coalescence estimate of Ref.~\cite{supp:zhang2020}. Table~\ref{tab:depth} tests (A) and the depth picture in four additional landscapes per $L$ ($2^{17}$ driving steps each; the first 4096 are discarded). (A) holds with $C_A\approx1$: $p_L(r)\,r^{2/3}$ stays between $0.61$ and $0.78$ near the ends, and $p_L(L/2)\,(L/2)^{2/3}=0.96$--$1.00$ for all $L$. The depth obeys $\PP(\lambda\ge r)\simeq(1.0\text{--}1.3)\,r^{-2/3}$, and the median size at given depth scales as $\lambda^{5/3}$; its local slope is 1.64 between the two deepest classes at $L=256$ and 512. Every StatDK reaches the bulk ($\lambda\ge L/4$), as do 97--98\% of family boundaries, whereas rearrangements confined to $\lambda<L/8$ never exceed $s=0.054$. A scale-free avalanche of size $S$ is thus the rearrangement of an end segment of length $\sim S^{3/5}$, which leaves the bulk of the family untouched; DKs are the rearrangements of the bulk.

\begin{table}[h]
\caption{Activity and depth of rearrangements in the RDP, four additional landscapes per $L$ ($2^{17}$ driving steps each), independent of the main simulations. The depth statistics use $5.1\times10^5$ transitions per $L$ after discarding the first 4096 steps of each landscape. Notation: $\delta_t(x)=y_t(x)-y_{t-1}(x)$; $\rho(x)=\min(x,L-x)$, the distance to the nearer endpoint; $p_L(x)=\Pr[\delta_t(x)>0]$, the probability that column $x$ moves in one driving step, averaged over the columns $x=r$ and $x=L-r$ at distance $r$; depth $\lambda_t=\max\{\rho(x):\delta_t(x)>0\}$; $S$, the avalanche area [Eq.~(2) of the Letter]; $s=S/L^{5/3}$. Ranges are over dyadic $r=2,4,\ldots,L/4$. Median sizes are conditioned on the stated depth class and normalized by the $5/3$ power of the class centre. $D$: StatDK, $s\ge1/2$. Family boundary: a step at which no edge remains shared by all paths of the current family.}
\label{tab:depth}
\begin{ruledtabular}
\begin{tabular}{lcccc}
 & $L=64$ & $L=128$ & $L=256$ & $L=512$\\
\hline
$p_L(L/2)\,(L/2)^{2/3}$ & 0.96 & 0.98 & 1.00 & 1.00\\
$p_L(r)\,r^{2/3}$ & 0.61--0.74 & 0.61--0.76 & 0.62--0.77 & 0.62--0.78\\
$\PP(\lambda\ge r)\,r^{2/3}$ & 0.98--1.14 & 0.99--1.19 & 0.99--1.23 & 0.99--1.27\\
median $S$, $8\le\lambda<16$, $/12^{5/3}$ & 0.62 & 0.60 & 0.60 & 0.60\\
median $S$, $L/4\le\lambda<L/2$, $/(3L/8)^{5/3}$ & 0.59 & 0.56 & 0.53 & 0.52\\
$\PP(\lambda\ge L/4)\times L^{2/3}$ & 2.81 & 2.89 & 2.96 & 2.98\\
$\PP(\lambda\ge L/4\,|\,D)$ & 1.000 & 1.000 & 1.000 & 1.000\\
$\PP(\lambda\ge L/4\,|\,\text{family boundary})$ & 0.98 & 0.98 & 0.98 & 0.97\\
$\max s$ for $\lambda<L/8$ & 0.054 & 0.047 & 0.047 & 0.049\\
\end{tabular}
\end{ruledtabular}
\end{table}

\subsection{Scope}
\label{sm:scope}
\emph{What is proved.} For exponential LPP, Theorem~\ref{thm:main} holds as stated, with the inputs of Refs.~\cite{supp:zhang2020,supp:balazs2026} translated to our coordinates as in Proposition~\ref{prop:lpp}. For the RDP of the Letter, the structural properties (H1)--(H4) are established in Sec.~\ref{sm:model}, so the theorem holds conditionally on the two estimates (A) and (B). The proof uses no other property of the disorder. The reduction is itself the result: once the wandering and coalescence exponents take their KPZ values, the avalanche exponent $2/5$ and the cutoff $L^{5/3}$ follow from the exact geometry of ordered, unique optimal paths, without any assumption of self-similarity.

\emph{(B) is not proved for the RDP.} Estimate (B) states that, over a distance $T$ from a driven end, the optimum wanders by $O(T^{2/3})$, with a tail that vanishes uniformly in $L$; it is a quantitative form of $\zeta=2/3$. In the exactly solvable models (exponential, geometric and Poissonian LPP), $\zeta=2/3$ is a theorem. It follows from the exact one-point (Tracy--Widom) fluctuations of the passage time and the moderate-deviation bounds that come with their determinantal structure~\cite{supp:johansson2000,supp:johansson2000b}. For models without exact solvability, $\zeta=2/3$ itself remains unproved. The rigorous results are non-sharp bounds on the exponents and relations between them, such as $\chi=2\zeta-1$ for the energy-fluctuation exponent $\chi$, which are derived under the assumption that the exponents exist~\cite{supp:chatterjee2013,supp:adh2017}. A recent bootstrap program narrows the gap~\cite{supp:ganguly2020}. For up-right LPP on $\mathbb Z^2$ with general weights, it derives transverse-fluctuation bounds of type (B), and optimal tail exponents of the passage time, from two assumptions: a strongly concave limit shape whose mean carries a correction of order $r^{1/3}$, and moderate-deviation bounds for the passage time on the scale $r^{1/3}$. For the RDP, (B) would thus reduce to proving that ground-state energy fluctuations are of order $L^{1/3}$ around a curved limit shape, which is precisely what remains open without exact solvability. Transferring those arguments from up-right paths to the three-step lattice would be a further, presumably routine, step.

\emph{Proving (A) seems to be harder.} Estimate (A) is the optimal coalescence exponent: two optima whose endpoints differ by one lattice unit still differ at distance $r$ from the end with probability $O(r^{-2/3})$, the ratio of the unit endpoint shift to the wandering width $r^{2/3}$. Even for exponential LPP, this optimal exponent was established only recently, for semi-infinite geodesics~\cite{supp:basu2019} and then for finite ones~\cite{supp:zhang2020}. To our knowledge, the existing proofs rely on estimates that are currently available only for solvable models, and the bootstrap program of Ref.~\cite{supp:ganguly2020} does not address coalescence. No exactly solvable structure is known for the three-step lattice with uniform site energies.

\emph{Evidence for the RDP.} Universality makes (A) and (B) expected for the RDP, which shares the KPZ exponents of the solvable models: the effective exponent approaches $7/5$ with the finite-size law of Ref.~\cite{supp:jogi1998} (Table~\ref{tab:scaling}), the family lifetime scales as $L^{2/3}$, and the energy gap to a distinct competitor scales as $L^{1/3}$ (Sec.~\ref{sm:mech}). Estimate (A) is verified directly: $p_L(r)\,r^{2/3}$ stays between $0.61$ and $0.78$ near the ends, and $p_L(L/2)\,(L/2)^{2/3}=0.96$--$1.00$ for $L=64$--$512$ (Table~\ref{tab:depth}). For the RDP, Theorem~\ref{thm:main} therefore has the status of the scaling relations used throughout the physics of disordered systems, such as $\tau=2-1/(1+\zeta)$, but with explicit hypotheses that can be checked separately, and it is unconditional for an exactly solvable model in the same universality class.

\emph{Limits of the theorem.} The constants are not explicit and $\varepsilon$ is not determined: the theorem neither locates the crossover $s_{1/2}\simeq0.29$ nor describes the DK excess at $s\simeq1/2$, which concern the scaling function at $s=O(1)$.

\section{From the lattice polymer to KPZ, Hamilton--Jacobi and Burgers shocks}
\label{sm:kpz}

\subsection{Finite temperature and the zero-temperature limit}
For a path $P$ from $(0,a)$ to $(x,y)$, let $E_\eta[P]=\sum_{j=0}^{x}\eta(j,y_P(j))$. At temperature $\vartheta>0$ (Boltzmann constant set to one), the partition function and free energy are
\begin{equation}
Z_\vartheta(x,y|a)=\sum_{P}e^{-E_\eta[P]/\vartheta},\qquad \mathcal F_\vartheta(x,y|a)=-\vartheta\ln Z_\vartheta,
\end{equation}
and the transfer recursion $Z_\vartheta(x,y|a)=e^{-\eta(x,y)/\vartheta}\sum_{d}Z_\vartheta(x-1,y-d|a)$ becomes the soft minimum
\begin{equation}
\mathcal F_\vartheta(x,y|a)=\eta(x,y)-\vartheta\ln\sum_{d=-1}^{1}e^{-\mathcal F_\vartheta(x-1,y-d|a)/\vartheta}.
\end{equation}
With $M_x(y|a)$, the minimum energy and $N_x(a,y)$ the number of admissible paths, $M_x-\vartheta\ln N_x\le\mathcal F_\vartheta\le M_x$, so $\mathcal F_\vartheta\to M_x$ as $\vartheta\to0$ at fixed $L$: Eq.~\eqref{sm:recursion} is the exact $\vartheta=0$ (min-plus) limit. At $\vartheta\to\infty$ every path has weight $1/N_x$; sampling it independently at each $t$ gives the uniform random bridges of Sec.~\ref{sm:bridges}.

\subsection{Continuum polymer, KPZ and Burgers}
For an elastic polymer $z(r)$ with stiffness $\kappa$ in a short-range correlated random potential $\mathcal V(r,z)$, the action is $\mathcal A_x[z]=\int_0^x[\tfrac\kappa2\dot z^2+\mathcal V(r,z)]dr$. For a regularized potential, the partition function obeys the Feynman--Kac equation $\partial_x\mathcal Z=(\vartheta/2\kappa)\partial_y^2\mathcal Z-(\mathcal V/\vartheta)\mathcal Z$, and the Cole--Hopf transformation $\mathcal F=-\vartheta\ln\mathcal Z$~\cite{supp:hopf1950,supp:cole1951} gives
\begin{equation}
\partial_x\mathcal F=\frac{\vartheta}{2\kappa}\partial_y^2\mathcal F-\frac{1}{2\kappa}(\partial_y\mathcal F)^2+\mathcal V .
\end{equation}
The height $h=-\mathcal F$ obeys the KPZ equation $\partial_xh=\nu\partial_y^2h+\tfrac\lambda2(\partial_yh)^2+\xi$ with $\nu=\vartheta/2\kappa$, $\lambda=1/\kappa$, $\xi=-\mathcal V$~\cite{supp:kpz1986,supp:halpin1995,supp:corwin2012}, and the velocity $u=\kappa^{-1}\partial_y\mathcal F$ obeys the forced Burgers equation $\partial_xu+u\partial_yu=\nu\partial_y^2u+\kappa^{-1}\partial_y\mathcal V$~\cite{supp:bec2007}; the polymer length $x$ plays the role of time. As $\vartheta\to0$, $\nu\to0$ and $\mathcal F$ tends to the minimal action $U$, the viscosity solution of the Hamilton--Jacobi equation $\partial_xU+(\partial_yU)^2/2\kappa=\mathcal V$~\cite{supp:bakhtin2018b,supp:bakhtin2018}. The lattice RDP and the continuum polymer share the KPZ scaling (wandering $L^{2/3}$, energy fluctuations $L^{1/3}$) but not their microscopic path measures. For white-noise forcing, the nonlinear equation requires a regularization-dependent additive counterterm, which does not affect slopes~\cite{supp:corwin2012}.

\subsection{Shocks as exchanges of minimizers}
Fix the starting point $(0,a)$ and let $U(x,y)$ be the minimal action over paths ending at $(x,y)$. The stationary paths of $\mathcal A_x[z]$ obey the Euler--Lagrange equation $\kappa\ddot z=\partial_z\mathcal V$. Away from caustics they come in smooth families, which we call \emph{branches}. A branch, labelled by $i$, is a family of locally minimizing paths $z_i(\cdot\,;x,y)$, one for each endpoint $(x,y)$ in an open region, depending smoothly on $(x,y)$; members of distinct branches run through distinct corridors of the random potential. The action of branch $i$,
\begin{equation}
\mathcal A_i(x,y)\equiv\mathcal A_x\big[z_i(\cdot\,;x,y)\big],
\end{equation}
is a smooth function of the endpoint and a classical solution of the Hamilton--Jacobi equation, $\partial_x\mathcal A_i+(\partial_y\mathcal A_i)^2/2\kappa=\mathcal V$. By the endpoint-variation formula (Sec.~\ref{sm:kpz}D), $\partial_y\mathcal A_i=\kappa\dot z_i(x;x,y)$, so the Burgers velocity carried by branch $i$,
\begin{equation}
u_i(x,y)\equiv\kappa^{-1}\partial_y\mathcal A_i(x,y)=\dot z_i(x;x,y),
\end{equation}
is the end slope of its member path. The minimal action is the lower envelope $U=\min_i\mathcal A_i$, which is the viscosity solution obtained as the $\vartheta\to0$ limit of $\mathcal F_\vartheta$.

Suppose that near a point $(x,y_*)$ only branches $1$ and $2$ compete, all others having strictly larger action, and that $\mathcal A_1(x,y_*)=\mathcal A_2(x,y_*)$ with $u_1\ne u_2$. Then $\mathcal A_2-\mathcal A_1$ changes sign once across $y_*$; take branch $1$ to be minimal for $y<y_*$. The minimizing path jumps from branch $1$ to branch $2$ at $y_*$. $U$ stays continuous, but its slope, and with it the velocity $u=\kappa^{-1}\partial_yU$, jumps from $u_-=u_1$ to $u_+=u_2$: this is a Burgers shock. Because $U$ is a lower envelope, its slope can only decrease across the crossing, so $u_->u_+$, and the Lax entropy condition holds automatically. Differentiating the equal-action condition $\mathcal A_1(x,y_*(x))=\mathcal A_2(x,y_*(x))$ along the shock and using the Hamilton--Jacobi equation of each branch, in which $\mathcal V$ cancels for continuous forcing, gives $\kappa(u_1-u_2)\,dy_*/dx=\kappa(u_1^2-u_2^2)/2$, i.e., the Rankine--Hugoniot speed
\begin{equation}
\frac{dy_*}{dx}=\frac{u_-+u_+}{2}.
\end{equation}

At finite temperature, and neglecting fluctuations within each branch, the two branches contribute $e^{-\mathcal A_1/\vartheta}+e^{-\mathcal A_2/\vartheta}$ to the partition function. With $\Delta u=u_--u_+$ and $\mathcal A_2-\mathcal A_1\simeq-\kappa\Delta u\,(y-y_*)$, this gives
\begin{equation}
u\simeq\frac{u_-+u_+}{2}-\frac{\Delta u}{2}\tanh\!\left[\frac{\kappa\Delta u\,(y-y_*)}{2\vartheta}\right],
\end{equation}
the viscous Burgers shock profile with $\nu=\vartheta/2\kappa$. The cusp is rounded over $\delta y\sim\vartheta/(\kappa\Delta u)=\vartheta/|\partial_y(\mathcal A_2-\mathcal A_1)|$. A shock thus marks a change of the minimizing branch, i.e., of the globally optimal path at fixed endpoint, and is not characterized by large values of the roughness or of the energy per se~\cite{supp:bec2007,supp:bec2002,supp:ledoussal2009}.

\subsection{The two-endpoint drive and the momentum contrast}
Our drive moves both endpoints. Let $M_L(a,b)$ be the minimal action between $(0,a)$ and $(L,b)$. The classical Burgers field scans $b$ at fixed $a$, $u_a(L,b)=\kappa^{-1}\partial_bM_L$, whereas the avalanche protocol scans the diagonal $a=b=t$, with $E_t=M_L(t,t)$; $t$ is a boundary-translation coordinate, not KPZ time. For branch $i$, let $z_i$ be its member joining $(0,a)$ to $(L,b)$, with momentum $p_i(r)=\kappa\dot z_i(r)$ and action $\mathcal A_i(a,b)$; the first variation of the action reduces to boundary terms, $\delta\mathcal A_i=p_i(L)\delta b-p_i(0)\delta a$, so
\begin{equation}
\frac{d}{dt}\mathcal A_i(t,t)=p_i(L)-p_i(0).
\label{sm:momentum}
\end{equation}

\begin{proposition}\label{prop:shock}
Let the actions $\mathcal A_1(t)\equiv\mathcal A_1(t,t)$ and $\mathcal A_2(t)\equiv\mathcal A_2(t,t)$ of two branches be continuously differentiable along the diagonal near $t_*$, all other branches having strictly larger action, with $\mathcal A_1(t_*)=\mathcal A_2(t_*)$ and $\mathcal A_1'(t_*)\ne\mathcal A_2'(t_*)$. Then the minimizing branch changes exactly once near $t_*$, and $H(t)=\min(\mathcal A_1,\mathcal A_2)$ has distinct one-sided derivatives at $t_*$.
\end{proposition}
\begin{proof}
$\Delta\mathcal A=\mathcal A_2-\mathcal A_1$ vanishes at $t_*$ with nonzero derivative, hence is strictly monotone nearby and changes sign once; on either side $H$ coincides with a different branch.
\end{proof}
We call such a cusp a boundary-translation shock. Its slope jump, $|[p_2(L)-p_2(0)]-[p_1(L)-p_1(0)]|$, involves both end momenta, unlike the classical shock strength $\kappa^{-1}|p_2(L)-p_1(L)|$.

\emph{Loading.} Consider an incumbent family pinned in a corridor below the advancing endpoints. Its path descends from $(0,t)$ into the corridor and rises back to $(L,t)$, so $p_1(0)<0<p_1(L)$ and, by Eq.~\eqref{sm:momentum}, its action grows with $t$; a competing corridor above has the opposite end slopes, and its action decreases. The gap $\Delta\mathcal A$ therefore closes at a rate set by the momentum contrast until the crossing. On the lattice, the momentum is a coarse-grained end slope, and the end-slope contrast $J_t(\ell)$ of Eq.~(4) of the Letter is the corresponding observable on the current path. While the bulk is pinned and the endpoints advance by one, $J_t$ increases by exactly $2/\ell$. A rearrangement of depth $\lambda<\ell$ (Sec.~\ref{sm:check}) leaves $y_t(\ell)$ and $y_t(L-\ell)$ unchanged, so $J_t$ keeps ramping through all such scale-free avalanches and drops only when a rearrangement reaches depth $\ell$: $J_t(L/8)$ is blind by construction to end-segment rearrangements. In KPZ scaling, the end momenta of a path displaced by $W\sim L^{2/3}$ over a length $\sim L$ are $p\sim\kappa W/L\sim L^{-1/3}$, and the energy gap between distinct corridors is $\sim L^{1/3}$; the gap therefore closes over $\sim L^{1/3}/L^{-1/3}=L^{2/3}$ driving steps, as the observed family lifetime ($0.80$--$0.82\,L^{2/3}$, coefficient of variation 0.46). The mechanism requires no loss of stability of the incumbent minimum and therefore no critical slowing down.

\emph{Relation to the GenDK catalog.} Proposition~\ref{prop:shock} gives a local one-to-one relation between transverse branch switches and cusps of $H(t)$. Identifying each GenDK with one such shock additionally requires that (i) each driving interval $(t-1,t]$ contains at most one isolated two-branch crossing, (ii) a family boundary occurs at $t$ if and only if such a crossing occurs, and (iii) each boundary window yields one distinct GenDK. Conditions (i)--(iii) suffice for a bijection between boundary-translation shocks, family boundaries and GenDKs. They are plausible for the large switches but have not been verified for every boundary, and small family switches may involve several nearly simultaneous crossings. The Letter therefore uses the shock picture as the mechanism and the family boundary as its operational lattice definition.

\section{Family classification: robustness and controls}
\label{sm:class}
\begin{figure}[h]
\centering\includegraphics[width=0.95\textwidth]{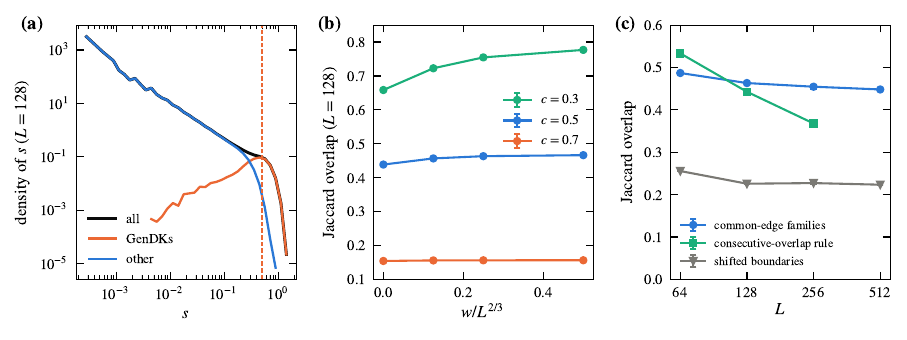}
\caption{Statistics of the classification of avalanches into genetic and statistical dragon kings, eight landscapes per $L$, $T=2^{18}$ driving steps each. Notation: $s=S/L^{5/3}$, with $S$ the avalanche area [Eq.~(2) of the Letter]. StatDK: avalanche with $s\ge c$, where $c=1/2$ unless stated. GenDK: largest avalanche within $w$ driving steps of a family boundary, with $w=\mathrm{round}(L^{2/3}/4)$ unless stated (End Matter, Appendix~A). Jaccard overlap: $J=|G\cap D|/|G\cup D|$, with $G$ and $D$ the sets of steps carrying a GenDK and a StatDK. Error bars: 95\% confidence intervals over the eight landscapes. (a) Probability density of $s$ at $L=128$, pooled over landscapes, in logarithmic bins of ratio $10^{0.1}$ (bins with at least 10 avalanches): all avalanches (black), GenDKs (orange) and all other avalanches (blue). Each class is normalized by the total number of avalanches, so orange plus blue equals black. Dashed orange vertical line: $s=1/2$. (b) $J$ at $L=128$ versus $w/L^{2/3}\in\{0,1/8,1/4,1/2\}$ [$w=\mathrm{round}(rL^{2/3})$ with $r=w/L^{2/3}$], for StatDK thresholds $c=0.3$ (green), $0.5$ (blue) and $0.7$ (orange). (c) $J$ versus $L$ for three definitions of the family boundaries. Blue circles: common-edge families of the Letter, in which a family ends when no edge is shared by all its paths. Green squares: consecutive-overlap rule, in which a family ends whenever two consecutive optimal paths share no edge ($L=64$--256). Gray triangles: shifted-boundary control, in which the common-edge boundary times are shifted circularly by 99 offsets evenly spaced between $10\lceil L^{2/3}\rceil$ and $T-10\lceil L^{2/3}\rceil$, GenDKs are reselected, and $J$ is averaged over offsets.}\label{fig:class}
\end{figure}

Table~\ref{tab:class} lists the classification statistics. In the shifted-boundary control, the sequence of family-boundary times is shifted circularly relative to the avalanche sequence by 99 offsets $\ge10\lceil L^{2/3}\rceil$. This keeps the number and spacing of boundaries and the selection rule, destroys their alignment with the avalanches, and measures the overlap that the rule ``largest avalanche near a boundary'' produces by itself. The observed Jaccard overlap is about twice the shifted one and exceeds every shift in every landscape. The last two rows give the fractions of selected GenDKs that occur before or after their boundary; the remainder occur exactly at the boundary. Fig.~\ref{fig:class}(b) shows the sensitivity to the association radius $w$ and to the StatDK threshold $c$: broadening the statistical class ($c=0.3$) increases $\Pr(D|G)$ and the Jaccard index but lowers the purity $\Pr(G|D)$; the asymmetry $\Pr(G|D)\gg\Pr(D|G)$ at $c\ge1/2$ is robust. With the weaker rule that starts a new family whenever two consecutive paths share no edge, sequences can be chained through different shared edges, and the Jaccard overlap falls with $L$ (0.53, 0.44, 0.37 for $L=64,128,256$): the common-edge intersection, not mere consecutive overlap, identifies the system-size corridors.

\begin{table}[h]
\caption{Classification statistics, eight landscapes per $L$, $T=2^{18}$ driving steps each. $G$ and $D$: indicators that the avalanche at a step is a GenDK (largest avalanche within $w=\mathrm{round}(L^{2/3}/4)$ steps of a family boundary) or a StatDK ($s=S/L^{5/3}\ge1/2$). Jaccard overlap: $J=|G\cap D|/|G\cup D|$, computed over the sets of steps with $G=1$ and with $D=1$. Shifted boundaries: the family-boundary times are shifted circularly by 99 offsets evenly spaced between $10\lceil L^{2/3}\rceil$ and $T-10\lceil L^{2/3}\rceil$, and GenDKs are reselected; ``mean'' is the average over offsets and landscapes, ``max'' the maximum over offsets and landscapes. ``StatDKs exactly at a boundary'': fraction of StatDKs occurring at a step at which a family ends. ``GenDKs before (after) boundary'': fraction of GenDKs occurring at a step $g$ with $g-b<0$ ($>0$), where $b$ is the nearest family boundary (ties assigned to the earlier one). All other entries are means over landscapes.}
\label{tab:class}
\begin{ruledtabular}
\begin{tabular}{lcccc}
 & $L=64$ & $L=128$ & $L=256$ & $L=512$\\
\hline
$\Pr(G=1|D=1)$ & 0.993 & 0.992 & 0.993 & 0.993\\
$\Pr(D=1|G=1)$ & 0.489 & 0.465 & 0.456 & 0.450\\
Jaccard $J$ & 0.487 & 0.463 & 0.455 & 0.448\\
$J$, shifted boundaries (mean) & 0.256 & 0.226 & 0.227 & 0.223\\
$J$, shifted boundaries (max) & 0.263 & 0.235 & 0.241 & 0.238\\
StatDKs exactly at a boundary & 0.957 & 0.955 & 0.954 & 0.952\\
GenDKs before boundary & 0.072 & 0.076 & 0.078 & 0.082\\
GenDKs after boundary & 0.043 & 0.042 & 0.044 & 0.042\\
\end{tabular}
\end{ruledtabular}
\end{table}

\section{Forecasting methods and dragon-king results}
\label{sm:forecast}
\subsection{Methods}
\emph{Targets and periods} are defined in the End Matter of the Letter. 

\emph{Boosted trees} follow Ref.~\cite{supp:friedman2001}: leaf-wise histogram trees fitted to the logistic-loss gradient and Hessian, leaf values $-\nu G/(H+\lambda)$ with $\nu=0.05$ and $\lambda=1$, 200 trees, 63 quantile bins per descriptor computed on training data, and at least 64 observations per leaf; the number of leaves (7, 15, 31) is chosen by validation AUC. 

\emph{Logistic regression} uses the standardized descriptors with an $L_2$ penalty $\|\bm a\|^2/(2C)$, $C\in\{0.1,1,10\}$ chosen on validation. 

\emph{Pattern-recognition traits}~\cite{supp:gelfand1976}: for each descriptor, training data define the questions ``below the 25th percentile'' and ``above the 75th percentile''; a trait specifies yes/no answers to questions about one, two or three distinct descriptors (4064 traits). A trait is kept if it occurs at least 10 times and in at least 10\% of training precursor times, in at most 10\% of background times, and with smoothed enrichment $[(n^++1)/(N^++2)]/[(n^-+1)/(N^-+2)]\ge2$; the alarm score is the fraction of kept traits satisfied at $t$. 

\emph{Benchmarks} for StatDKs: current energy, current width (signs from training means), their Mahalanobis distance from the training background, and the time since the last StatDK. 

\emph{Calibration}: scores are mapped to probabilities by a two-parameter logistic fit on validation data (non-negative slope) and scored on the test period by the Brier skill $1-B/B_0$ relative to the constant training prevalence. 

\emph{Removal tests} refit the boosted trees without the energy group $(E_t,\overline E_t,\beta_{E,t})$, the width group, or the activity group $(V_t,F_t)$, and add or isolate $\ln(1+\tau_t)$, with $\tau_t$ the time since the last StatDK.

\subsection{Results}
Tables~\ref{tab:auc}--\ref{tab:bench} report the results. All 99 label shifts gave a smaller AUC than the observed one in all 288 comparisons (32 landscapes, three targets, three methods); the largest shifted AUC was 0.537. Boosted trees dominate logistic regression, which dominates the traits, for all targets and $L$. GenDK targets are less predictable than StatDK targets because about half of the GenDKs are modest rearrangements completing a family switch (Sec.~\ref{sm:class}); the intersection target behaves like StatDKs. The width group carries the most information; the energy and activity groups contribute less, activity mattering more at $L=64$ and energy at larger $L$. The time since the last StatDK alone gives AUC $\simeq0.69$, reflecting the quasi-periodic recurrence, and adds information to the state descriptors.

\begin{table}[h]
\caption{Area under the receiver-operating-characteristic curve (AUC) on the test period, for the occurrence of at least one target event at steps $t+1,\ldots,t+5$ ($H=5$). Targets: GenDK, StatDK, and ``Both'' (an avalanche that is both). Each landscape is split into training $[0,T/2)$, validation $[T/2,3T/4)$ and test $[3T/4,T)$ periods, $T=2^{18}$, separated by gaps (End Matter, Appendix~C). Methods use the eight descriptors of Table~I of the Letter. Traits: pattern-recognition traits. Logistic: $L_2$-penalized logistic regression. Boosted trees: 7, 15 or 31 leaves, selected by validation AUC. Methods are specified in Sec.~\ref{sm:forecast}A. Entries are means over eight landscapes per $L$; all 95\% confidence half-widths are at most $0.009$.}
\label{tab:auc}
\begin{ruledtabular}
\begin{tabular}{llccc}
$L$ & Target & Traits & Logistic & Boosted trees\\
\hline
64 & GenDK & 0.672 & 0.716 & 0.761\\
 & StatDK & 0.681 & 0.736 & 0.791\\
 & Both & 0.682 & 0.737 & 0.791\\
\hline
128 & GenDK & 0.679 & 0.726 & 0.781\\
 & StatDK & 0.699 & 0.758 & 0.831\\
 & Both & 0.699 & 0.758 & 0.831\\
\hline
256 & GenDK & 0.686 & 0.734 & 0.795\\
 & StatDK & 0.721 & 0.771 & 0.857\\
 & Both & 0.721 & 0.771 & 0.857\\
\hline
512 & GenDK & 0.695 & 0.740 & 0.807\\
 & StatDK & 0.750 & 0.786 & 0.874\\
 & Both & 0.750 & 0.786 & 0.874\\
\end{tabular}
\end{ruledtabular}
\end{table}

\begin{table}[h]
\caption{Operational measures of StatDK forecasts, target: at least one StatDK ($s\ge1/2$) at steps $t+1,\ldots,t+5$; test period $[3T/4,T)$, $T=2^{18}$; means over eight landscapes per $L$. AP gain: average precision of the score divided by the test prevalence of the target (1 for a random score). Brier skill: $1-B/B_0$, where $B$ is the mean squared error of probabilities calibrated by a two-parameter logistic fit on the validation period, and $B_0$ that of the constant training prevalence. Alarms: test steps at which the score exceeds the 90th percentile of its validation-period scores. Alarm time: percentage of test steps in alarm. Anticipated: percentage of test StatDKs for which an alarm was raised during at least one of the five preceding steps. Methods as in Table~\ref{tab:auc}.}\label{tab:ops}
\begin{ruledtabular}
\begin{tabular}{llcccc}
$L$ & Method & AP gain & Brier skill & Alarm time (\%) & Anticipated (\%)\\
\hline
64 & Traits & 1.93 & 0.052 & 10.2 & 58.5\\
 & Logistic & 2.09 & 0.114 & 10.0 & 62.2\\
 & Boosted trees & 2.66 & 0.193 & 10.0 & 66.6\\
\hline
128 & Traits & 2.24 & 0.043 & 10.2 & 57.7\\
 & Logistic & 2.58 & 0.100 & 10.0 & 62.6\\
 & Boosted trees & 3.70 & 0.196 & 9.9 & 71.7\\
\hline
256 & Traits & 2.70 & 0.037 & 10.3 & 55.5\\
 & Logistic & 3.03 & 0.077 & 10.0 & 61.3\\
 & Boosted trees & 4.90 & 0.171 & 9.9 & 74.1\\
\hline
512 & Traits & 3.30 & 0.032 & 10.1 & 57.2\\
 & Logistic & 3.48 & 0.058 & 9.8 & 60.5\\
 & Boosted trees & 6.08 & 0.137 & 10.0 & 77.3\\
\end{tabular}
\end{ruledtabular}
\end{table}

\begin{table}[h]
\caption{Test AUC for at least one StatDK ($s\ge1/2$) at steps $t+1,\ldots,t+5$, for single-variable benchmarks and for boosted trees with modified inputs; test period $[3T/4,T)$, $T=2^{18}$; means over eight landscapes per $L$. Energy $E_t$ [Eq.~(1) of the Letter] and width $W_t$ (Sec.~\ref{sm:model}A): the current value used as the score, with sign fixed by the training means. Mahalanobis: distance of $(E_t,W_t)$ from the mean of the training steps not followed by a StatDK, using their covariance. Time since last StatDK: $\tau_t$, the number of steps since the most recent StatDK, used directly as the score. Boosted trees, full: the eight descriptors of Table~I of the Letter. Removal tests refit the trees without the energy group $(E_t,\overline E_t,\beta_{E,t})$, the width group $(W_t,\overline W_t,\beta_{W,t})$ or the activity group $(V_t,F_t)$. ``full $+\ln(1+\tau_t)$'' adds $\ln(1+\tau_t)$ as a ninth input, and ``$\ln(1+\tau_t)$ only'' uses it alone. All modified models use the number of leaves selected for the full model.}
\label{tab:bench}
\begin{ruledtabular}
\begin{tabular}{lcccc}
 & $L=64$ & $L=128$ & $L=256$ & $L=512$\\
\hline
Energy $E_t$ & 0.603 & 0.647 & 0.681 & 0.711\\
Width $W_t$ & 0.587 & 0.628 & 0.642 & 0.656\\
Mahalanobis $(E_t,W_t)$ & 0.534 & 0.559 & 0.574 & 0.590\\
Time since last StatDK & 0.689 & 0.689 & 0.689 & 0.689\\
Boosted trees, full & 0.791 & 0.831 & 0.857 & 0.874\\
without energy group & 0.769 & 0.800 & 0.823 & 0.837\\
without width group & 0.710 & 0.722 & 0.736 & 0.751\\
without activity group & 0.760 & 0.806 & 0.839 & 0.862\\
full + $\ln(1+\tau_t)$ & 0.822 & 0.852 & 0.869 & 0.881\\
$\ln(1+\tau_t)$ only & 0.695 & 0.692 & 0.695 & 0.693\\
\end{tabular}
\end{ruledtabular}
\end{table}

\section{Size-resolved predictability: complements}
\label{sm:size}
\begin{figure}[h]
\centering\includegraphics[width=0.95\textwidth]{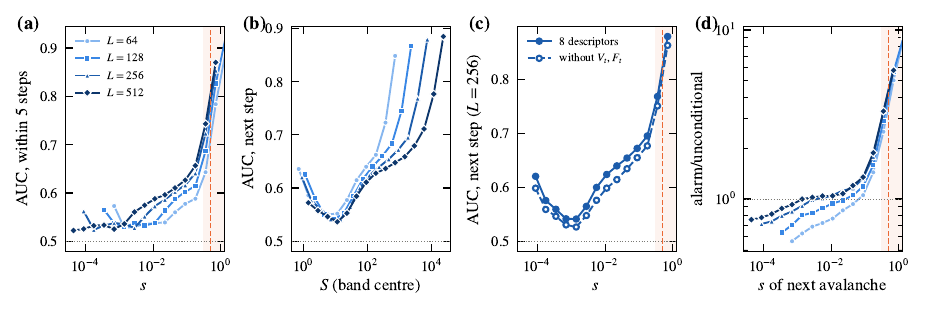}
\caption{Size-resolved test-period forecasts of the next avalanches by gradient-boosted trees with 15 leaves (Sec.~\ref{sm:forecast}A; End Matter, Appendix~C). Each landscape is split into training $[0,T/2)$, validation $[T/2,3T/4)$ and test $[3T/4,T)$ periods, $T=2^{18}$; eight landscapes per $L$. Size bands are $s\in[2^k,2^{k+1})$, $k=-15,\ldots,0$, with $s=S/L^{5/3}$ and $S$ the avalanche area [Eq.~(2) of the Letter]. Points are placed at the geometric band centre and shown only for bands with at least 100 events in the training and test periods of every landscape. Curves are means over the eight landscapes for $L=64$, 128, 256 and 512 (light to dark blue; circles, squares, triangles and diamonds); 95\% confidence intervals are not drawn. AUC: area under the receiver-operating-characteristic curve. Dotted horizontal line: AUC $=0.5$ in (a)--(c) and ratio $=1$ in (d). In (a), (c) and (d), dashed orange vertical line: StatDK threshold $s=1/2$; orange shading: $s\ge0.29$, where half or more of the avalanches are genetic DKs (Table~\ref{tab:scaling}). (a) AUC for at least one avalanche in the band at steps $t+1,\ldots,t+5$, versus band centre $s$. (b) AUC for $S_{t+1}$ in the band, versus band centre in absolute size $S=sL^{5/3}$. (c) AUC for $S_{t+1}$ in the band at $L=256$, for trees using the eight descriptors of Table~I of the Letter (solid line, filled circles) and the six remaining after removing the activity descriptors $V_t$ and $F_t$ (dashed line, open circles). (d) Ratio of the distribution of $s_{t+1}$ over alarm steps to its distribution over all test steps, per band, pooled over the eight landscapes, for bands with at least 200 avalanches; logarithmic vertical axis. Alarm steps are those at which the score of trees trained to forecast a StatDK ($s\ge1/2$) at step $t+1$ exceeds the 90th percentile of its validation-period scores.}
\label{fig:size}
\end{figure}

Figure~\ref{fig:size} complements Fig.~3 of the Letter. (a) With a five-step horizon, the same pattern holds, with lower values because the target becomes common for small bands. (b) Plotted against the absolute size $S$, the boosted-tree AUCs of the scale-free bands for different $L$ nearly collapse: the weak skill in the scale-free range is a property of the avalanche size, not of $s$, and is not associated with family switches (it is unchanged when GenDKs are removed from the positives). This is consistent with the depth picture of Sec.~\ref{sm:check}: an avalanche of size $S$ involves only an end segment of length $\sim S^{3/5}$, independently of $L$. (c) Removing the two activity descriptors lowers this skill by 0.01--0.03, so part of it reflects short-range correlations of recent sizes. (d) Under the alarms of a model trained for the next StatDK (10\% alarm time), the conditional size distribution of the next avalanche is depleted at small sizes, nearly unchanged near the top of the scale-free range, and enhanced by a factor 5.0--6.0 in the DK range: the alarm predicts a DK, not a generically larger avalanche.

Table~\ref{tab:fam} compares family switches with other avalanches of the same size. Within a band, GenDKs are on average about 20\% larger than the other avalanches, and skill increases with size; the comparison therefore reweights the other avalanches to the size distribution of the GenDKs. After reweighting, most of the boosted-tree preference for GenDKs disappears (it vanishes at $L=64$ and 128 and is reduced at $L=256$ and 512): it is largely a size effect. In contrast, for $1/4\le s<1/2$, where GenDKs are the majority, $J_t$ ranks them above size-matched non-switch avalanches in 31 of 32 landscapes: the loading measured by the end-slope contrast is specific to the family switch. In the band $1/8\le s<1/4$, where family switches are a minority of small rearrangements, neither score separates the two classes consistently. The end-slope contrast with $\ell=L/4$ gives slightly higher next-step DK AUCs (0.88 for all $L$) than the value $\ell=L/8$ fixed beforehand and used throughout.

\begin{table}[h]
\caption{Size-matched comparison of genetic DKs (GenDKs) with other avalanches of the same size band, test period $[3T/4,T)$, $T=2^{18}$, eight landscapes per $L$. Bands are defined on $s_{t+1}=S_{t+1}/L^{5/3}$. Positives are the steps $t$ preceding an avalanche in the band that is a GenDK (G) or is not (O); negatives, common to both, are the steps preceding an avalanche outside the band. O$_m$: the O positives reweighted to the size histogram of the G positives in eight logarithmic bins per octave. Two scores are evaluated by the area under the receiver-operating-characteristic curve (AUC): boosted trees with 15 leaves, trained on the training period $[0,T/2)$ for the event that $S_{t+1}$ lies in the band (``trees''), and the end-slope contrast $J_t(L/8)$ [Eq.~(4) of the Letter] with no fitted parameter (``$J_t$''). $N_G$, $N_O$: numbers of G and O positives summed over the eight landscapes. $\Delta\log_2s$: mean of $\log_2s_{t+1}$ over G minus that over O. AUCs and $\Delta\log_2s$ are means over landscapes. Last column: number of landscapes in which the AUC of $J_t$ for G exceeds that for O$_m$.}
\label{tab:fam}
\begin{ruledtabular}
\begin{tabular}{llcccccccccc}
$L$ & band & $N_G$ & $N_O$ & $\Delta\log_2 s$ & trees G & trees O & trees O$_m$ & $J_t$ G & $J_t$ O & $J_t$ O$_m$ & $J_t$: G$>$O$_m$ \\
\hline
64 & $[1/8,1/4)$ & 2939 & 20451 & 0.18 & 0.666 & 0.662 & 0.667 & 0.679 & 0.669 & 0.675 & 5/8 \\
 & $[1/4,1/2)$ & 16688 & 7582 & 0.27 & 0.728 & 0.711 & 0.729 & 0.728 & 0.701 & 0.706 & 8/8 \\
\hline
128 & $[1/8,1/4)$ & 2052 & 12850 & 0.19 & 0.707 & 0.680 & 0.682 & 0.688 & 0.676 & 0.680 & 7/8 \\
 & $[1/4,1/2)$ & 10775 & 4539 & 0.28 & 0.756 & 0.721 & 0.748 & 0.738 & 0.702 & 0.701 & 8/8 \\
\hline
256 & $[1/8,1/4)$ & 1390 & 8167 & 0.19 & 0.705 & 0.694 & 0.702 & 0.692 & 0.684 & 0.692 & 3/8 \\
 & $[1/4,1/2)$ & 7000 & 2793 & 0.27 & 0.780 & 0.739 & 0.751 & 0.746 & 0.697 & 0.713 & 7/8 \\
\hline
512 & $[1/8,1/4)$ & 903 & 5053 & 0.18 & 0.718 & 0.710 & 0.710 & 0.686 & 0.687 & 0.689 & 4/8 \\
 & $[1/4,1/2)$ & 4496 & 1705 & 0.27 & 0.788 & 0.747 & 0.754 & 0.744 & 0.710 & 0.690 & 8/8 \\
\end{tabular}
\end{ruledtabular}
\end{table}

\section{Mechanism: loading profiles and the gap to a distant competitor}
\label{sm:mech}
\subsection{Superposed epochs}
\begin{figure}[h]
\centering\includegraphics[width=0.95\textwidth]{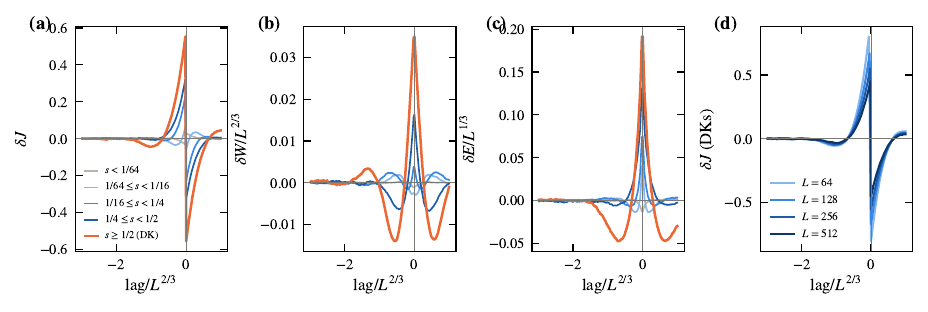}
\caption{Superposed-epoch averages around avalanches, over the whole record of eight landscapes per $L$ ($T=2^{18}$ driving steps each). For an avalanche at step $t_{\rm event}$, an observable $X_t$ is read at lags $t-t_{\rm event}$ from $-3L^{2/3}$ to $+L^{2/3}$ (rounded to integers). It is averaged over all avalanches of a size class whose lag window lies within the record, then over landscapes, and the record mean $\overline X$ is subtracted: $\delta X=\langle X_t\rangle-\overline X$. Observables at step $t$ are computed from the optimal path at step $t$, i.e., after the avalanche when $t=t_{\rm event}$. Horizontal axis: lag$/L^{2/3}$. Thin gray lines: zero lag and $\delta X=0$. (a)--(c) $L=256$, with classes of $s=S_{t_{\rm event}}/L^{5/3}$: $s<1/64$ (gray), $1/64\le s<1/16$ (light blue), $1/16\le s<1/4$ (medium blue), $1/4\le s<1/2$ (dark blue) and $s\ge1/2$ (StatDKs; thick orange). (a) $\delta J$, with $J_t\equiv J_t(L/8)$ the end-slope contrast [Eq.~(4) of the Letter]. (b) $\delta W/L^{2/3}$, with $W_t$ the rms width of the optimal path (Sec.~\ref{sm:model}A). (c) $\delta E/L^{1/3}$, with $E_t$ the optimal energy [Eq.~(1) of the Letter]. (d) $\delta J$ around StatDKs for $L=64$, 128, 256 and 512 (light to dark blue).}
\label{fig:epoch}
\end{figure}

Figure~\ref{fig:epoch} shows the average of $J_t$, $W_t$ and $E_t$ (minus their means) around avalanches in classes of $s$, with the lag scaled by $L^{2/3}$. For DKs, the three observables ramp up over $\sim L^{2/3}$ steps and drop at the switch, and the profiles for different $L$ collapse; the amplitude decreases steadily for smaller classes and vanishes in the scale-free range. These profiles condition on future events and are not forecasts; the forecasts are those of Fig.~3 of the Letter.

\subsection{Energy gap to a geometrically separated competitor}
\begin{figure}[h]
\centering\includegraphics[width=0.75\textwidth]{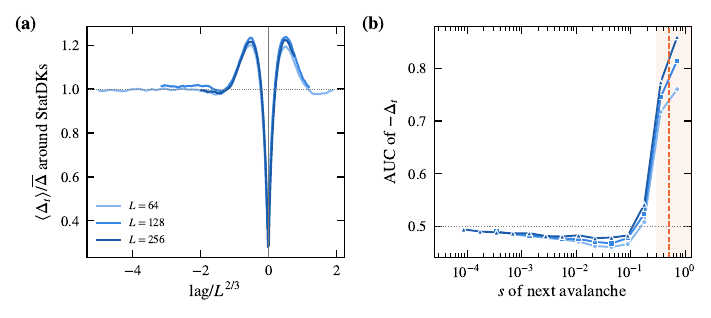}
\caption{Energy gap $\Delta_t$ [Eq.~\eqref{sm:gap}] between the optimal path and the lowest-energy path crossing the midline $x_g=L/2$ at least $d=\lceil L^{2/3}/2\rceil$ sites away from it, for $L=64$, 128 and 256 (light to dark blue). Eight landscapes per $L$, $2^{16}$ driving steps each, the first 200 discarded; whole records, no fitted parameter. (a) Mean of $\Delta_t$ around StatDKs ($s\ge1/2$, $s=S/L^{5/3}$), divided by the time average $\overline\Delta$ of $\Delta_t$, versus lag $(t-t_{\rm event})/L^{2/3}$, for lags from $-80$ to $+30$ steps. Thin gray vertical line: zero lag; dotted line: ratio $1$. (b) Area under the receiver-operating-characteristic curve (AUC) of the score $-\Delta_t$ for the event $s_{t+1}\in[2^k,2^{k+1})$, $k=-15,\ldots,0$, versus band centre, for bands with at least 200 events per landscape; mean over landscapes, markers as in Fig.~\ref{fig:size}. Dotted line: AUC $=0.5$; dashed orange vertical line: $s=1/2$; orange shading: $s\ge0.29$.}
\label{fig:gap}
\end{figure}

With the backward recursion $\widetilde D_t(x,y)=\eta(x,y)+\min_d\widetilde D_t(x+1,y+d)$, $\widetilde D_t(L,t)=\eta(L,t)$, the minimum energy of a complete path constrained to visit $(x_g,y)$ is $\mathcal C_t(x_g,y)=D_t(x_g,y)+\widetilde D_t(x_g,y)-\eta(x_g,y)$, and $E_t=\min_y\mathcal C_t$. At the midline $x_g=L/2$, we define the gap to the best competitor crossing at least $d=\lceil L^{2/3}/2\rceil$ sites away from the optimum,
\begin{equation}
\Delta_t=\min_{|y-y_t(x_g)|\ge d}\mathcal C_t(x_g,y)-E_t\ \ge0 .
\label{sm:gap}
\end{equation}
A small $\Delta_t$ means that a macroscopically distinct path is nearly degenerate with the incumbent. Over $2^{16}$ steps in eight landscapes per $L$, the mean $\Delta_t$ one step before a StatDK is 0.46, 0.36 and 0.28 of its overall mean, and $-\Delta_t$ ranks the next StatDK with AUC 0.76, 0.81 and 0.86 for $L=64,128,256$, while for the scale-free bands its AUC is 0.46--0.49 (Fig.~\ref{fig:gap}). Unlike $J_t$, $\Delta_t$ requires the site energies of the currently accessible region; it belongs to a richer information set and is shown as a diagnostic of the mechanism, not as a forecast. The gap does not shrink gradually: the competitor selected at the midline is not a fixed branch, and $\Delta_t$ stays at or above its mean until the step preceding the DK, where it collapses [Fig.~\ref{fig:gap}(a)]; the gradual approach is carried by the loading of the incumbent, measured by $J_t$ and $E_t$ (Fig.~\ref{fig:epoch}). The mean gap grows as the KPZ energy scale $L^{1/3}$ (0.83, 1.03, 1.35 for $L=64,128,256$), whereas its value one step before a DK stays $\approx0.38$: DKs occur when a macroscopically distinct path becomes degenerate with the incumbent. Under a transverse field $f$ at the midline, the minimum $\min_y[\mathcal C_t(x_g,y)-f(y-y_t(x_g))]$ is the lower envelope of straight lines, and the optimal crossing point jumps at the slopes of its lower convex hull: an exact finite-lattice static avalanche under a field~\cite{supp:ledoussal2009}, which connects the boundary-driven avalanches studied here to field-driven ones.

\section{Random-bridge controls}
\label{sm:bridges}
To test whether energetic selection matters, we replaced the optimal paths by (B1) independent uniformly random bridges with the same endpoints and steps, and (B2) uniformly random bridges conditioned not to cross their predecessor, $y_t(x)\ge y_{t-1}(x)$. Both are sampled exactly by counting completions: for B1, with $N_r(d)$ the number of $r$-step sequences summing to $d$, the step $h$ at displacement $z$ and column $x$ is drawn with probability $N_{L-x-1}(-z-h)/N_{L-x}(-z)$; for B2 the counts are computed backward with the lower barrier $z\ge z_{t-1}(x)-1$. The signed area $A_t$ [Eq.~(2) of the Letter] can be negative for B1, whose paths cross. Table~\ref{tab:bridges} compares the probability of collective events $|A_t|\ge L^{5/3}/2$ ($6\times14\,000$ transitions per $L$ for the bridges; the RDP values use the main simulations). Free bridges have transverse fluctuations $\sim L^{1/2}$ and areas $\sim L^{3/2}$, so their collective-scale events vanish as $L$ grows; the non-crossing constraint alone concentrates areas around ordinary shifts and produces essentially none. The abundance of DKs requires repeated optimization in a persistent landscape.

\begin{table}[h]
\caption{Frequency of collective-scale rearrangements for optimized and random directed paths with the same jointly translated endpoints and step set $\{-1,0,1\}$. RDP: optimal paths [Eq.~(1) of the Letter], eight landscapes per $L$. B1: independent, uniformly random bridges drawn afresh at each step $t$. B2: uniformly random bridges conditioned on $y_t(x)\ge y_{t-1}(x)$ for all $x$. For B1 and B2, six independent sequences of 14\,000 transitions per $L$. Columns 2--4: fraction of transitions with $|A_t|\ge L^{5/3}/2$, where $A_t=\sum_xw_x[y_t(x)-y_{t-1}(x)]$ is the signed area [Eq.~(2) of the Letter], so that $A_t=S_t\ge0$ for the RDP and B2. Columns 5--6: percentage of B1 transitions with $A_t<0$, and with $y_t(x)<y_{t-1}(x)$ for at least one $x$.}
\label{tab:bridges}
\begin{ruledtabular}
\begin{tabular}{rccccc}
$L$ & RDP & B1 & B2 & B1 negative (\%) & B1 crossing (\%)\\
\hline
8 & 0.2018 & 0.1749 & 0.0290 & 14.3 & 43.8\\
16 & 0.1108 & 0.0584 & 0.0000 & 22.9 & 64.8\\
32 & 0.0629 & 0.0175 & 0.0000 & 29.7 & 80.1\\
64 & 0.0376 & 0.0049 & 0.0000 & 35.2 & 89.4\\
128 & 0.0229 & 0.0012 & 0.0000 & 39.5 & 94.6\\
\end{tabular}
\end{ruledtabular}
\end{table}

\section{Scale mixing: how pooling hides dragon kings}
\label{sm:mix}
\subsection{Single domain}
Consider domains, each with a characteristic scale $S_m\propto L^{5/3}$ and a size density
\begin{equation}
p(S|S_m)=\frac{1}{\mathcal N(S_m)}\,S^{-(1+\mu)}\,\phi(S/S_m),\qquad \phi(u)=e^{-u^{\delta}}\left[1+A\,e^{-(\ln u)^2/2\theta^2}\right],
\label{sm:single}
\end{equation}
for $S\ge S_0$, with $\mu=2/5$, a cutoff of sharpness $\delta$, and a DK bump of amplitude $A$ and logarithmic width $\theta$ centered at $S_m$. Because $\mu>0$, the normalization $\mathcal N(S_m)=\int_{S_0}^\infty S^{-1-\mu}\phi(S/S_m)dS=S_0^{-\mu}/\mu+O(S_m^{-\mu})$ is independent of $S_m$ for $S_m\gg S_0$, so normalized and unnormalized shapes can be mixed with the same weights.

\subsection{Mixture}
Let $\Pi(S_m)$ be the density of domain scales (including any size dependence of the event rate per domain). The pooled density is $P(S)=\int\Pi(S_m)p(S|S_m)dS_m$. With $u=S/S_m$, $dS_m=S\,u^{-2}du$,
\begin{equation}
P(S)\propto S^{-(1+\mu)}\int\Pi\!\left(\frac{S}{u}\right)\phi(u)\,\frac{S}{u^2}\,du .
\label{sm:pool}
\end{equation}

\emph{Uniform mixture}, $\Pi=1/(b-a)$ on $[a,b]$. For $a\ll S\ll b$, $\int_{S/b}^{S/a}\phi(u)u^{-2}du=b/S+C_\phi+O(S/b)$ with $C_\phi=\int_0^\infty[\phi(u)-1]u^{-2}du=-\Gamma(1-1/\delta)+A\int_0^\infty e^{-u^\delta-(\ln u)^2/2\theta^2}u^{-2}du$. Hence
\begin{equation}
P(S)=S^{-(1+\mu)}\left[\frac{b}{b-a}+C_\phi\frac{S}{b-a}+O\!\left(\frac{S^2}{b(b-a)}\right)\right]:
\end{equation}
the exponent is unchanged, and the bump survives only as a correction of relative order $S/(b-a)$, which grows toward the upper end of the mixture.

\emph{Power-law mixture}, $\Pi(S_m)=\sigma S_*^{\sigma}S_m^{-(1+\sigma)}$ for $S_m\ge S_*$, as for faults whose lengths are power-law distributed~\cite{supp:sornette1991}. Then $\Pi(S/u)S/u^2=\sigma S_*^\sigma S^{-\sigma}u^{\sigma-1}$ and, for $S\gg S_*$,
\begin{equation}
P(S)=\sigma S_*^{\sigma}K_\phi(\sigma)\,S^{-(1+\mu+\sigma)}\left[1+O\big((S_*/S)^{\sigma}\big)\right],\qquad K_\phi(\sigma)=\int_0^\infty u^{\sigma-1}\phi(u)\,du=\frac{\Gamma(\sigma/\delta)}{\delta}+A\,K_b(\sigma).
\end{equation}
Three conclusions follow. (i) The pooled density is an exact power law with exponent $1+\mu+\sigma$, larger by $\sigma$~\cite{supp:sornette1991}; the uniform result above is the special case $\sigma\to-1$ restricted to a finite interval and does not generalize. (ii) The bump contributes the same power of $S$ as the background, so the pooled density has no shoulder at all; the DKs only renormalize the prefactor, by $K_\phi/K_\phi|_{A=0}$. (iii) The fraction of pooled events at size $S$ that are DKs of their own domain, i.e., satisfy $S\ge cS_m$,
\begin{equation}
F_{\rm DK}=\frac{\int_c^\infty u^{\sigma-1}\phi(u)\,du}{\int_0^\infty u^{\sigma-1}\phi(u)\,du},
\end{equation}
is independent of $S$. For $\mu=2/5$, $\delta=3$, $A=2$, $\theta=0.6$ and $c=1/2$, $F_{\rm DK}=0.31$ for $\sigma=0.3$ and 0.49 for $\sigma=0.6$: DKs are hidden in plain sight at every scale. Numerical integration of Eq.~\eqref{sm:pool} confirms the fitted slope ($-2.008$ for $\sigma=0.6$, predicted $-2$) and the constant enhancement (1.62--1.66, predicted 1.62).

\subsection{Pooled RDP catalogs}
\begin{figure}[h]
\centering\includegraphics[width=0.95\textwidth]{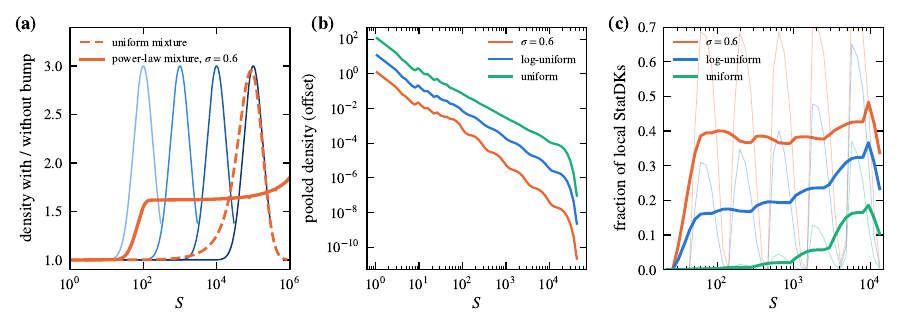}
\caption{Pooling of avalanche-size densities with different characteristic scales $S_m$. (a) Ratio of the unnormalized size density with a DK bump ($A=2$) to that without ($A=0$), versus $S$. Thin lines, light to dark blue: single domains, $p(S|S_m)$ of Eq.~\eqref{sm:single} with $S_m=10^2$, $10^3$, $10^4$ and $10^5$. Orange lines: pooled densities $P(S)$ of Eq.~\eqref{sm:pool}, with $\Pi(S_m)$ uniform on $[10^2,10^5]$ (dashed) and with $\Pi(S_m)\propto S_m^{-(1+\sigma)}$, $S_m\ge S_*=10^2$, $\sigma=0.6$ (thick; integration cut at $S_m=10^7$). Parameters of Eq.~\eqref{sm:single}: $\mu=2/5$, $\delta=3$ and $\theta=0.6$. (b) Pooled densities of the measured RDP avalanche catalogs for $L=16,32,\ldots,512$ (eight landscapes per $L$, first 1000 steps discarded), $\sum_Lw_Lp_L(S)$, with $p_L$ the normalized catalog densities, $S_m=L^{5/3}$ and $\sum_Lw_L=1$. Weights: $w_L\propto S_m^{-0.6}$ (orange; $\Pi\propto S_m^{-1.6}$, $\sigma=0.6$), $w_L$ constant (blue; log-uniform $\Pi\propto S_m^{-1}$, $\sigma=0$) and $w_L\propto S_m$ (green; uniform $\Pi$). The three curves are multiplied by 1, 10 and 100, respectively; logarithmic bins of ratio $1.18$. (c) Fraction of pooled events at size $S$ that are StatDKs of their own catalog ($S\ge L^{5/3}/2$), with the weights and colors of (b): per bin (thin) and running mean over a logarithmic window of one period $2^{5/3}$ of the set of scales $S_m$ (thick).}
\label{fig:mix}
\end{figure}

We pooled the measured catalogs for $L=16,\ldots,512$ (factor 2 in $L$, i.e., $2^{5/3}$ in $S_m$) with weights corresponding to $\Pi\propto S_m^{-1.6}$ ($\sigma=0.6$), to a log-uniform $\Pi$ ($\sigma=0$) and to a uniform $\Pi$. The pooled slopes over $30\le S\le0.3\cdot512^{5/3}$ are $-2.02$, $-1.58$ and $-1.36$, respectively. The fraction of pooled events that are StatDKs of their own catalog, averaged over one period $2^{5/3}$ of the discrete set of scales, is nearly constant for the power-law weights (0.40 and 0.38 at $S=10^2$ and $10^3$), increases slowly for log-uniform weights, and grows from 0.003 to 0.17 between $S=10^2$ and $10^4$ for uniform weights (Fig.~\ref{fig:mix}), as predicted. The absence of a visible shoulder in an aggregate catalog is therefore not evidence of the absence of DKs; their detection and forecasting require analyzing events at the scale of the interacting system.

\begingroup
\makeatletter
\let\RDPoriginalLabel\label
\def\label#1{%
  \def\RDPthisLabel{#1}\def\RDPlastBibItem{LastBibItem}%
  \ifx\RDPthisLabel\RDPlastBibItem
    \RDPoriginalLabel{LastBibItemSM}%
  \else
    \RDPoriginalLabel{#1}%
  \fi
}
\makeatother

\endgroup


\begin{thebibliography}{99}
\bibitem{bak1987} P. Bak, C. Tang, and K. Wiesenfeld, Self-organized criticality: An explanation of the $1/f$ noise, Phys. Rev. Lett. \textbf{59}, 381 (1987).
\bibitem{fisher1998} D. S. Fisher, Collective transport in random media: From superconductors to earthquakes, Phys. Rep. \textbf{301}, 113 (1998).
\bibitem{sethna2001} J. P. Sethna, K. A. Dahmen, and C. R. Myers, Crackling noise, Nature (London) \textbf{410}, 242 (2001).
\bibitem{sornette2006book} D. Sornette, \textit{Critical Phenomena in Natural Sciences}, 2nd ed. (Springer, Berlin, 2006).
\bibitem{pruessner2012} G. Pruessner, \textit{Self-Organised Criticality} (Cambridge University Press, Cambridge, 2012).
\bibitem{salje2014} E. K. H. Salje and K. A. Dahmen, Crackling noise in disordered materials, Annu. Rev. Condens. Matter Phys. \textbf{5}, 233 (2014).
\bibitem{clauset2009} A. Clauset, C. R. Shalizi, and M. E. J. Newman, Power-law distributions in empirical data, SIAM Rev. \textbf{51}, 661 (2009).
\bibitem{bak1996} P. Bak, \textit{How Nature Works} (Copernicus, New York, 1996).
\bibitem{geller1997} R. J. Geller, D. D. Jackson, Y. Y. Kagan, and F. Mulargia, Earthquakes cannot be predicted, Science \textbf{275}, 1616 (1997).
\bibitem{sornette2002} D. Sornette, Predictability of catastrophic events: Material rupture, earthquakes, turbulence, financial crashes, and human birth, Proc. Natl. Acad. Sci. USA \textbf{99}, 2522 (2002).
\bibitem{sornette2009} D. Sornette, Dragon-kings, black swans and the prediction of crises, Int. J. Terraspace Sci. Eng. \textbf{2}, 1 (2009).
\bibitem{sornette2012} D. Sornette and G. Ouillon, Dragon-kings: Mechanisms, statistical methods and empirical evidence, Eur. Phys. J. Spec. Top. \textbf{205}, 1 (2012).
\bibitem{laherrere1998} J. Laherr\`ere and D. Sornette, Stretched exponential distributions in nature and economy: ``Fat tails'' with characteristic scales, Eur. Phys. J. B \textbf{2}, 525 (1998).
\bibitem{pisarenko2012} V. F. Pisarenko and D. Sornette, Robust statistical tests of dragon-kings beyond power law distributions, Eur. Phys. J. Spec. Top. \textbf{205}, 95 (2012).
\bibitem{janczura2012} J. Janczura and R. Weron, Black swans or dragon-kings? A simple test for deviations from the power law, Eur. Phys. J. Spec. Top. \textbf{205}, 79 (2012).
\bibitem{cavalcante2013} H. L. D. de S. Cavalcante, M. Ori\'a, D. Sornette, E. Ott, and D. J. Gauthier, Predictability and suppression of extreme events in a chaotic system, Phys. Rev. Lett. \textbf{111}, 198701 (2013).
\bibitem{lin2018} Y. Lin, K. Burghardt, M. Rohden, P.-A. No\"el, and R. M. D'Souza, Self-organization of dragon king failures, Phys. Rev. E \textbf{98}, 022127 (2018).
\bibitem{jogi1998} P. J\"ogi and D. Sornette, Self-organized critical random directed polymers, Phys. Rev. E \textbf{57}, 6936 (1998).
\bibitem{kpz1986} M. Kardar, G. Parisi, and Y.-C. Zhang, Dynamic scaling of growing interfaces, Phys. Rev. Lett. \textbf{56}, 889 (1986).
\bibitem{halpin1995} T. Halpin-Healy and Y.-C. Zhang, Kinetic roughening phenomena, stochastic growth, directed polymers and all that, Phys. Rep. \textbf{254}, 215 (1995).
\bibitem{bec2007} J. Bec and K. Khanin, Burgers turbulence, Phys. Rep. \textbf{447}, 1 (2007).
\bibitem{kardar1987} M. Kardar and Y.-C. Zhang, Scaling of directed polymers in random media, Phys. Rev. Lett. \textbf{58}, 2087 (1987).

\bibitem{SM} See Supplemental Material for derivations, robustness tests, benchmarks and controls

\bibitem{zhang2020}
L. Zhang,
Optimal exponent for coalescence of finite geodesics
in exponential last passage percolation,
Electron. Commun. Probab. \textbf{25}, 1--14 (2020).

\bibitem{balazs2026}
M. Bal\'azs, R. Basu, and S. Bhattacharjee,
Geodesic trees in last passage percolation and
some related problems,
Ann. Inst. Henri Poincar\'e Probab. Stat.
\textbf{62}, 2157--2198 (2026).

\bibitem{bakhtin2018} Y. Bakhtin and K. Khanin, On global solutions of the random Hamilton--Jacobi equations and the KPZ problem, Nonlinearity \textbf{31}, R93 (2018).
\bibitem{friedman2001} J. H. Friedman, Greedy function approximation: A gradient boosting machine, Ann. Stat. \textbf{29}, 1189 (2001).
\bibitem{molchan1991} G. M. Molchan, Structure of optimal strategies in earthquake prediction, Tectonophysics \textbf{193}, 267 (1991).
\bibitem{gelfand1976} I. M. Gelfand, Sh. A. Guberman, V. I. Keilis-Borok, L. Knopoff, F. Press, E. Ya. Ranzman, I. M. Rotwain, and A. M. Sadovsky, Pattern recognition applied to earthquake epicenters in California, Phys. Earth Planet. Inter. \textbf{11}, 227 (1976).
\bibitem{scheffer2009} M. Scheffer, J. Bascompte, W. A. Brock, V. Brovkin, S. R. Carpenter, V. Dakos, H. Held, E. H. van Nes, M. Rietkerk, and G. Sugihara, Early-warning signals for critical transitions, Nature (London) \textbf{461}, 53 (2009).
\bibitem{schwartz1984} D. P. Schwartz and K. J. Coppersmith, Fault behavior and characteristic earthquakes: Examples from the Wasatch and San Andreas fault zones, J. Geophys. Res. \textbf{89}, 5681 (1984).

\bibitem{li2025dkearthquakes}
J. Li, D. Sornette, Z. Wu, and H. Li,
New horizon in the statistical physics of earthquakes:
Dragon-king theory and dragon-king earthquakes,
Rev. Geophys. Planet. Phys. \textbf{56},
225--242 (2025) (in Chinese).

\bibitem{sornette2026rupture}
D. Sornette, X. Wei, and X. Chen,
Self-arresting and runaway earthquakes: Nucleation,
propagation, Gutenberg--Richter law, and dragon-king events,
Phys. Rev. E \textbf{114}, 014309 (2026).

\bibitem{alava2006} M. J. Alava, P. K. V. V. Nukala, and S. Zapperi, Statistical models of fracture, Adv. Phys. \textbf{55}, 349 (2006).
\bibitem{bec2002} J. Bec, R. Iturriaga, and K. Khanin, Topological shocks in Burgers turbulence, Phys. Rev. Lett. \textbf{89}, 024501 (2002).

\bibitem{sornette1991}  D. Sornette, C.Vanneste and A. Sornette, Dispersion of b-values in Gutenberg-Richter law as a consequence of a proposed fractal nature of continental faulting, Geophys. Res. Lett. {\bf 18}, 897-900 (1991).

\end{thebibliography}

\begin{thebibliography}{99}

\bibitem{supp:jogi1998}
P. J\"ogi and D. Sornette,
Self-organized critical random directed polymers,
Phys. Rev. E \textbf{57}, 6936--6943 (1998).
doi:10.1103/PhysRevE.57.6936.

\bibitem{supp:huse1985}
D. A. Huse and C. L. Henley,
Pinning and roughening of domain walls in Ising
systems due to random impurities,
Phys. Rev. Lett. \textbf{54}, 2708--2711 (1985).
doi:10.1103/PhysRevLett.54.2708.

\bibitem{supp:kardar1987}
M. Kardar and Y.-C. Zhang,
Scaling of directed polymers in random media,
Phys. Rev. Lett. \textbf{58}, 2087--2090 (1987).
doi:10.1103/PhysRevLett.58.2087.

\bibitem{supp:johansson2000}
K. Johansson,
Shape fluctuations and random matrices,
Commun. Math. Phys. \textbf{209}, 437--476 (2000).
doi:10.1007/s002200050027.

\bibitem{supp:zhang2020}
L. Zhang,
Optimal exponent for coalescence of finite geodesics
in exponential last passage percolation,
Electron. Commun. Probab. \textbf{25},
Paper No. 74, 14 pp. (2020).
doi:10.1214/20-ECP354.

\bibitem{supp:balazs2026}
M. Bal\'azs, R. Basu, and S. Bhattacharjee,
Geodesic trees in last passage percolation
and some related problems,
Ann. Inst. Henri Poincar\'e Probab. Stat.
\textbf{62}, 2157--2198 (2026).
doi:10.1214/25-AIHP1582.

\bibitem{supp:johansson2000b}
K. Johansson,
Transversal fluctuations for increasing
subsequences on the plane,
Probab. Theory Relat. Fields
\textbf{116}, 445--456 (2000).
doi:10.1007/s004400050258.

\bibitem{supp:chatterjee2013}
S. Chatterjee,
The universal relation between scaling exponents
in first-passage percolation,
Ann. Math. \textbf{177}, 663--697 (2013).
doi:10.4007/annals.2013.177.2.7.

\bibitem{supp:adh2017}
A. Auffinger, M. Damron, and J. Hanson,
\textit{50 Years of First-Passage Percolation},
University Lecture Series, Vol.~68
(American Mathematical Society, Providence, 2017).
doi:10.1090/ulect/068.

\bibitem{supp:ganguly2020}
S. Ganguly and M. Hegde,
Optimal tail exponents in general last passage
percolation via bootstrapping and geodesic geometry,
Probab. Theory Relat. Fields
\textbf{186}, 221--284 (2023).
doi:10.1007/s00440-023-01204-w.

\bibitem{supp:basu2019}
R. Basu, S. Sarkar, and A. Sly,
Coalescence of geodesics in exactly solvable
models of last passage percolation,
J. Math. Phys. \textbf{60}, 093301 (2019).
doi:10.1063/1.5093799.

\bibitem{supp:hopf1950}
E. Hopf,
The partial differential equation
$u_t+uu_x=\mu u_{xx}$,
Commun. Pure Appl. Math.
\textbf{3}, 201--230 (1950).
doi:10.1002/cpa.3160030302.

\bibitem{supp:cole1951}
J. D. Cole,
On a quasi-linear parabolic equation
occurring in aerodynamics,
Q. Appl. Math. \textbf{9}, 225--236 (1951).
doi:10.1090/qam/42889.

\bibitem{supp:kpz1986}
M. Kardar, G. Parisi, and Y.-C. Zhang,
Dynamic scaling of growing interfaces,
Phys. Rev. Lett. \textbf{56}, 889--892 (1986).
doi:10.1103/PhysRevLett.56.889.

\bibitem{supp:halpin1995}
T. Halpin-Healy and Y.-C. Zhang,
Kinetic roughening phenomena, stochastic growth,
directed polymers and all that: Aspects of
multidisciplinary statistical mechanics,
Phys. Rep. \textbf{254}, 215--414 (1995).
doi:10.1016/0370-1573(94)00087-J.

\bibitem{supp:corwin2012}
I. Corwin,
The Kardar--Parisi--Zhang equation
and universality class,
Random Matrices Theory Appl.
\textbf{1}, 1130001 (2012).
doi:10.1142/S2010326311300014.

\bibitem{supp:bec2007}
J. Bec and K. Khanin,
Burgers turbulence,
Phys. Rep. \textbf{447}, 1--66 (2007).
doi:10.1016/j.physrep.2007.04.002.

\bibitem{supp:bakhtin2018b}
Y. Bakhtin and L. Li,
Zero temperature limit for directed polymers
and inviscid limit for stationary solutions
of stochastic Burgers equation,
J. Stat. Phys. \textbf{172}, 1358--1397 (2018).
doi:10.1007/s10955-018-2104-z.

\bibitem{supp:bakhtin2018}
Y. Bakhtin and K. Khanin,
On global solutions of the random
Hamilton--Jacobi equations and the KPZ problem,
Nonlinearity \textbf{31}, R93--R121 (2018).
doi:10.1088/1361-6544/aa99a6.

\bibitem{supp:bec2002}
J. Bec, R. Iturriaga, and K. Khanin,
Topological shocks in Burgers turbulence,
Phys. Rev. Lett. \textbf{89}, 024501 (2002).
doi:10.1103/PhysRevLett.89.024501.

\bibitem{supp:ledoussal2009}
P. Le Doussal and K. J. Wiese,
Size distributions of shocks and static avalanches
from the functional renormalization group,
Phys. Rev. E \textbf{79}, 051106 (2009).
doi:10.1103/PhysRevE.79.051106.

\bibitem{supp:friedman2001}
J. H. Friedman,
Greedy function approximation:
A gradient boosting machine,
Ann. Stat. \textbf{29}, 1189--1232 (2001).
doi:10.1214/aos/1013203451.

\bibitem{supp:gelfand1976}
I. M. Gelfand, Sh. A. Guberman, V. I. Keilis-Borok,
L. Knopoff, F. Press, E. Ya. Ranzman,
I. M. Rotwain, and A. M. Sadovsky,
Pattern recognition applied to earthquake
epicenters in California,
Phys. Earth Planet. Inter.
\textbf{11}, 227--283 (1976).
doi:10.1016/0031-9201(76)90067-4.

\bibitem{supp:sornette1991}
D. Sornette, C. Vanneste, and A. Sornette,
Dispersion of $b$-values in the
Gutenberg--Richter law as a consequence of
a proposed fractal nature of continental faulting,
Geophys. Res. Lett. \textbf{18}, 897--900 (1991).
doi:10.1029/91GL01124.

\end{thebibliography}
\end{document}